\documentclass[sigconf,nonacm,balance=false]{acmart}

\usepackage{booktabs}
\usepackage{tikz}
\usepackage{pgfplots}
\usepgfplotslibrary{groupplots}
\usepgfplotslibrary{fillbetween}
\pgfplotsset{compat=1.18}
\usepackage[ruled,vlined]{algorithm2e}
\usepackage{enumitem}

\newtheorem*{remark}{Remark}
\newtheorem{assumption}{Assumption}

\pgfplotsset{
    airplot/.style={
        tick label style={font=\scriptsize},
        label style={font=\footnotesize},
        axis lines*=left,
        grid=major,
        grid style={gray!20},
        line width=0.8pt
    }
}

\title{Repeated Linear Contract under Joint Learning}

\author{Hari Prapan}
\affiliation{%
  \institution{Indian Institute of Technology Gandhinagar}
  \city{Gandhinagar}
  \country{India}}
\email{hari.prapan@iitgn.ac.in}

\author{Manisha Padala}
\affiliation{%
  \institution{Indian Institute of Technology Gandhinagar}
  \city{Gandhinagar}
  \country{India}}
\email{manisha.padala@iitgn.ac.in}

\begin{abstract}
We study repeated linear contracting in a principal--agent setting where action qualities are initially unknown to both the principal and the agent. Existing work typically assumes either that the agent knows the action qualities and best responds immediately to each offered contract, or that a learning agent interacts with a principal who already knows the environment. We consider the joint-learning regime in which both parties learn simultaneously from the same stochastic interaction. The agent follows a no-regret learning rule, while the principal must learn which action to induce and which contract to offer. We show that the principal can identify the complete-information optimal action and learn a near-optimal contract lying in its complete-information inducibility region with high probability after finitely many interactions. At the same time, the agent achieves sublinear regret relative to the best response to the sequence of contracts it receives. Our results extend repeated linear contracting to settings in which both sides learn from endogenous feedback.
\end{abstract}



\begin{document}

\maketitle 

\section{Introduction}
\label{sec:introduction}

Large language models (LLMs)~\cite{achiam2023gpt} are increasingly accessed through intermediary platforms that provide unified access to multiple models~\cite{openrouter2025,notdiamond2025,vercel2025}.
A user submits a query to the platform, while the platform selects the
underlying LLM and incurs the corresponding inference cost. Since available
models differ in both quality and cost, the user and the platform need not
have perfectly aligned objectives: the user values response quality, whereas
the platform may prefer a cheaper model.

Existing LLM routing methods typically learn a policy that directly assigns
queries to models using predicted response quality, query difficulty,
preference data, latency, or budget constraints
~\cite{chen2023frugalgpt,ding2024hybrid,hu2024routerbench,ong2024routellm}.
These approaches generally treat routing as a cooperative optimization
problem in which a single decision-maker trades off quality and cost. In a
strategic setting, however, the user may not control the routing decision:
the platform chooses the model and bears its cost. The user must therefore
influence the platform indirectly through incentives.

\noindent\textbf{Principal--agent interaction.}
Strategic routing is an instance of a broader principal--agent problem in
which one party seeks to influence the action of another whose objective is
not perfectly aligned with its own. The principal values the outcome
generated by the action, while the agent incurs the action-dependent cost. A
standard mechanism is an \emph{outcome-contingent contract}, under which the
principal commits to a payment determined by the realized outcome and the
agent chooses the action maximizing its own utility. Foundational work on
moral hazard and hidden action established the role of informative
performance signals and optimal incentive schemes
~\citep{holmstrom1979moral,grossman1983analysis}, while more recent work
studies the algorithmic properties of simple, including linear,
contracts~\citep{duetting2019simple}.

\noindent\textbf{One-sided learning in repeated contracting.}
Classical contract models typically assume that action costs and outcome
distributions are known. In repeated interactions, however, action quality
may be unknown and must be learned through experience. Ho et
al.~\citep{ho2016adaptive} formulate adaptive contract design as a repeated
bandit problem; Zhu et al.~\citep{zhu2023sample} study the sample and regret
complexity of online contract learning; and Bacchiocchi et
al.~\citep{bacchiocchi2025piecewise} exploit the piecewise-linear structure of
linear contracts to obtain sharper guarantees. In these models, uncertainty
lies primarily on the principal's side, while the agent knows the environment
and best responds to each offered contract.

A complementary line of work studies learning agents interacting with a
principal. Guruganesh et al.~\citep{guruganesh2024contracting} analyze
repeated contracting against a no-regret learner, while Lin and
Chen~\citep{lin2025generalized} consider broader classes of adaptive agents,
including no-regret, no-swap-regret, and mean-based learners. In these
settings, however, the underlying action environment is known to the
principal.

\noindent\textbf{Coupled principal--agent learning.}
We study the regime in which \emph{both} parties must learn. The principal
knows the action costs but not their qualities, and the agent is initially
uncertain about the same qualities. In each round, the principal offers a
scalar outcome-contingent contract, the agent selects an action using its
current estimates, and a stochastic outcome is realized. The principal
observes both the selected action and the outcome, but payments cannot depend
directly on the action identity. This captures, for example, strategic LLM
routing when model costs are known but response qualities must be learned
through interaction.

This creates a qualitatively different learning problem. The choice of agent
under a fixed contract changes as its estimates evolve, while those estimates
themselves depend on the actions previously selected. Thus, repeatedly
offering the same contract need not yield samples from the same action, and
the induced feedback is history dependent rather than stationary. The
principal must simultaneously learn which action is optimal to induce and
where its inducing contract lies, while obtaining samples only through the
actions selected by the learning agent.

Our information structure also separates \emph{observability} from
\emph{contractibility}. Although the principal observes the selected action,
it cannot condition payment on that identity and therefore cannot directly
force or subsidize a desired action. Related distinctions arise in repeated
agency models in which actions are observed but not verifiable for explicit
contracting~\citep{pearce1998interaction}. Here, action observations are
useful for learning, but incentives must still operate solely through
outcome-contingent payments.

\noindent\textbf{Our contributions.}
We formulate this interaction as an online principal--agent bandit with known
action costs and unknown action qualities, where the principal and agent learn
from the same stochastic feedback. Our main contributions are as follows.

\begin{itemize}[leftmargin=*]

    \item We introduce \textsc{Adaptive Incentive Refinement (AIR)}, a
    two-stage contract-learning algorithm. \textsc{AIR-I}
    (Algorithm~\ref{alg:air-pair}) adaptively eliminates suboptimal candidate
    switching points and identifies the complete-information optimal adjacent
    action pair, while \textsc{AIR-II}
    (Algorithm~\ref{alg:air-loc}) locally refines the corresponding switching
    point to obtain a near-optimal incentive.

    \item We prove that \textsc{AIR-I} identifies the unique
    complete-information optimal pair $(j^*,i^*)$ with probability at least
    $1-\delta$ after finitely many interactions. The identification complexity
    depends on the minimum adjacent quality gap, the minimum inducibility
    width, and the principal-value gap
    (Theorem~\ref{thm:pair-identification}).

    \item Conditional on identifying the optimal pair, we show that
    \textsc{AIR-II} returns an incentive $\widehat\alpha$ satisfying
    $\alpha^*\leq\widehat\alpha\leq\alpha^*+\epsilon$ while remaining inside
    the complete-information inducibility region of the optimal action
    (Theorem~\ref{thm:incentive-localization}). Consequently, the principal's
    complete-information utility is within $\epsilon$ of the optimum
    (Corollary~\ref{cor:principal-value}).

    \item Despite the principal's adaptive sequence of contracts, the UCB
    agent retains sublinear regret for any adaptively chosen incentive
    sequence (Theorem~\ref{thm:agent-regret}).

    \item We empirically evaluate AIR on synthetic instances, examining how the sample complexity of optimal-pair identification and contract localization depends on key problem parameters, including the principal-value gap and inducibility width. We further demonstrate the effectiveness of adaptive exploration against fixed-grid baseline.

\end{itemize}

\section{Related Work}
\label{sec:related-work}

Our work lies at the intersection of online contract learning and contracting with adaptive agents. The key distinction is that the unknown action qualities affect both the principal's payoff and the agent's utility, so both parties must learn from the same interaction, while the principal is restricted to a scalar outcome-contingent contract.

\noindent\textbf{Algorithmic and online contract design.}
Classical principal--agent theory studies incentive design under moral hazard and hidden action~\citep{holmstrom1979moral,grossman1983analysis}. More recent work develops an algorithmic theory of simple contracts, including linear contracts~\citep{duetting2019simple}. In online settings, Ho et al.\ study adaptive contract design through repeated interaction~\citep{ho2016adaptive}, Zhu et al.\ analyze sample and regret complexity for online contract learning~\citep{zhu2023sample}, and Bacchiocchi et al.\ exploit the piecewise-linear structure induced by linear contracts to obtain sharper guarantees~\citep{bacchiocchi2025piecewise}. These models place uncertainty primarily on the principal's side: the agent knows its utilities and responds according to a fixed complete-information best-response map. In our setting, the agent must also learn the unknown action qualities, so its response to a fixed contract can evolve over time.

\noindent\textbf{Contracting with learning agents.}
Guruganesh et al.\ study repeated contracting against a no-regret learner~\citep{guruganesh2024contracting}, while Lin and Chen consider broader classes of adaptive agents, including no-regret, no-swap-regret, and mean-based learners~\citep{lin2025generalized}. In these models, the underlying contract environment is known to the principal. We instead consider coupled learning: the principal and the agent are uncertain about the same action qualities and update their information from the same realized outcomes.

\noindent\textbf{Principal--agent bandits and incentivized exploration.}
Several works study two-sided learning with richer forms of intervention. Scheid et al.\ consider principal--agent bandits with arm-specific additive transfers~\citep{scheid2024incentivized}; Liu and Ratliff study a learning agent whose arm rewards are unknown while the principal learns the incentives required to induce actions~\citep{liu2025principal}; and Dogan et al.\ estimate unknown agent rewards from observed choices under action-dependent incentives~\citep{dogan2023estimating}. Related work on Bayesian exploration instead uses recommendations and information disclosure to induce statistically useful actions~\citep{mansour2022bayesian}. These mechanisms provide the principal with action-specific or recommendation-based control. By contrast, our principal can influence behavior only through a single outcome-contingent parameter that acts on all actions simultaneously.

Thus, our setting combines three features that are typically studied separately: the principal does not know the environment, the agent is itself learning, and incentives are restricted to a common outcome-contingent contract. We study whether the principal can nevertheless identify the complete-information optimal action pair and localize an approximately optimal inducing contract, while the learning agent maintains sublinear regret.

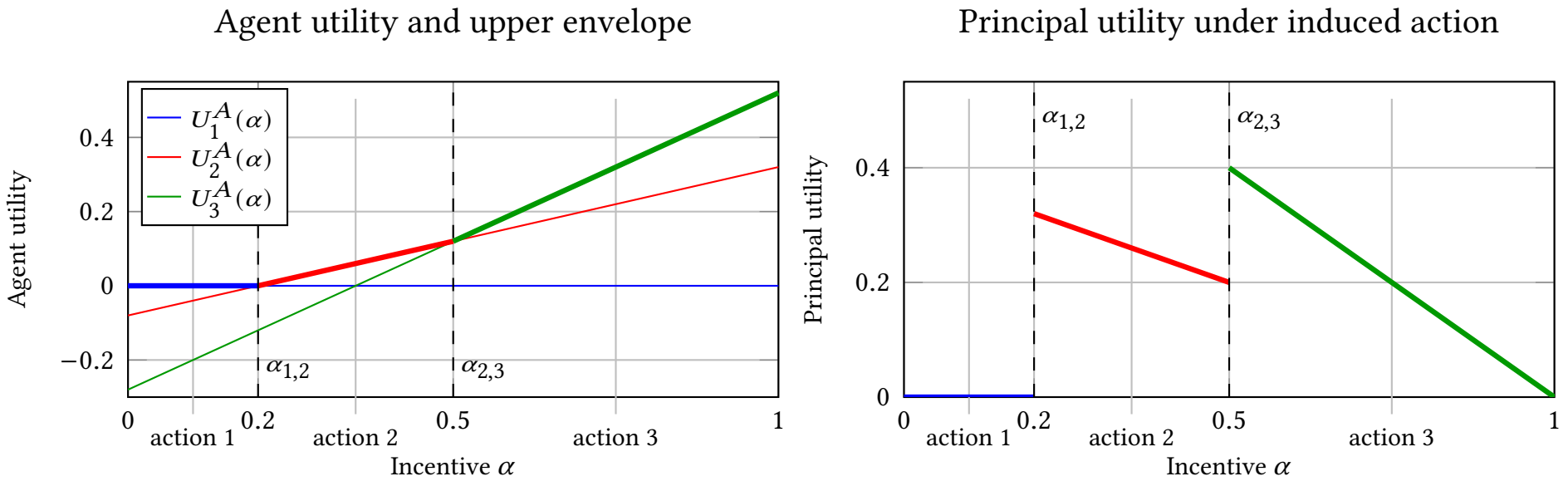
\begin{figure*}[t]
    \centering
    \begin{tikzpicture}
    \begin{groupplot}[
        group style={group size=2 by 1, horizontal sep=1.0cm},
        width=0.38\textwidth,
        height=0.23\textwidth,
        xmin=0, xmax=1,
        xlabel={Incentive $\alpha$},
        grid=major,
        legend style={font=\scriptsize},
        tick label style={font=\scriptsize},
        label style={font=\scriptsize},
        title style={font=\small},
        xtick={0,0.2,0.5,1},
        extra x ticks={0.1,0.35,0.75},
        extra x tick labels={action 1, action 2, action 3},
        extra x tick style={
            tick style={draw=none},
            font=\tiny,
            yshift=-1.0ex
        }
    ]

    \nextgroupplot[
        ylabel={Agent utility},
        ymin=-0.30, ymax=0.55,
        title={Agent utility and upper envelope},
        legend style={at={(0.02,0.98)}, anchor=north west, font=\tiny, inner sep=1pt, row sep=-2pt},
        legend image post style={xscale=0.45}
    ]

        \addplot[blue, domain=0:1, samples=2] {0};
        \addlegendentry{$U_1^A(\alpha)$}

        \addplot[red, domain=0:1, samples=2] {0.4*x-0.08};
        \addlegendentry{$U_2^A(\alpha)$}

        \addplot[green!60!black, domain=0:1, samples=2] {0.8*x-0.28};
        \addlegendentry{$U_3^A(\alpha)$}

        \addplot[blue, very thick, domain=0:0.2, samples=2] {0};
        \addplot[red, very thick, domain=0.2:0.5, samples=2] {0.4*x-0.08};
        \addplot[green!60!black, very thick, domain=0.5:1, samples=2] {0.8*x-0.28};

        \addplot[dashed] coordinates {(0.2,-0.30) (0.2,0.55)};
        \addplot[dashed] coordinates {(0.5,-0.30) (0.5,0.55)};

        \node[font=\tiny, anchor=west, inner sep=1.5pt] at (axis cs:0.2,-0.23) {$\alpha_{1,2}$};
        \node[font=\tiny, anchor=west, inner sep=1.5pt] at (axis cs:0.5,-0.23) {$\alpha_{2,3}$};

    \nextgroupplot[
        ylabel={Principal utility},
        ymin=0, ymax=0.55,
        title={Principal utility under induced action}
    ]

        \addplot[blue, very thick, domain=0:0.2, samples=2] {0};
        \addplot[red, very thick, domain=0.2:0.5, samples=2] {0.4*(1-x)};
        \addplot[green!60!black, very thick, domain=0.5:1, samples=2] {0.8*(1-x)};

        \addplot[dashed] coordinates {(0.2,0) (0.2,0.55)};
        \addplot[dashed] coordinates {(0.5,0) (0.5,0.55)};

        \node[font=\tiny, anchor=west, inner sep=1.5pt] at (axis cs:0.2,0.48) {$\alpha_{1,2}$};
        \node[font=\tiny, anchor=west, inner sep=1.5pt] at (axis cs:0.5,0.48) {$\alpha_{2,3}$};

    \end{groupplot}
    \end{tikzpicture}

\caption{Agent and principal utilities as functions of the incentive parameter $\alpha$ for the three-action example.}
\Description{Two panels illustrate a three-action linear-contract example.
The left panel shows the agent utility lines and their upper envelope,
with switches at $\alpha=0.2$ and $\alpha=0.5$.
The right panel shows the principal utility for the induced action,
which decreases within each inducibility region and changes branch at the same switching points.}
\label{fig:utility-geometry}
\end{figure*}

\section{Preliminaries}
\label{sec:preliminaries}

We first describe the complete-information linear-contract model. We then introduce the online learning setting in which action qualities are unknown to both the principal and the agent.

\subsection{Classical linear contracts}
\label{sec:classical-contract}

Consider a principal--agent interaction with a finite action set
$\mathcal A=[K]$. Each action $i\in[K]$ has cost $c_i\geq 0$ to the agent and quality $q_i\in[0,1]$. When action $i$ is selected, a binary outcome $Y\in\{0,1\}$ is realized according to \(
Y\sim\operatorname{Bernoulli}(q_i).
\)

The principal offers a linear contract parameterized by $\alpha\in[0,1]$ and pays the agent $\alpha Y$. Hence, if action $i$ is selected, the expected utilities of the agent and principal are
\begin{equation}
U_i^A(\alpha)
=
\alpha q_i-c_i,
\qquad
U_i^P(\alpha)
=
(1-\alpha)q_i.
\label{eq:utilities}
\end{equation}

Under complete information, the agent selects a utility maximizing action \[
a^*(\alpha)
\in
\arg\max_{i\in[K]}
\left\{
\alpha q_i-c_i
\right\},\]
with ties broken in favor of the principal. The principal therefore solves
\(\max_{\alpha\in[0,1]}
\;
(1-\alpha)q_{a^*(\alpha)}.\) 
When the inducible actions are indexed in increasing order of cost and quality, changes in the best response occur between consecutive inducible actions. If actions $i$ and $i+1$ are consecutive on the upper envelope of the agent's utility lines, their switching point is
\begin{equation}
\alpha_i^*
=
\frac{c_{i+1}-c_i}{q_{i+1}-q_i}.
\label{eq:switch}
\end{equation}
The action induced by a contract remains constant between consecutive switching points, the inducibility region of action
$i$ is
\begin{equation}
I_i^*=[\alpha_{i-1}^*,\alpha_i^*].
\label{eq:inducibility-region}
\end{equation}
We write $w_{\min}=\min_{i\in[K]}|I_i^*|>0$ for the minimum width of these regions. For a fixed induced action, the principal's utility $(1-\alpha)q_i$ decreases with $\alpha$. Thus, the best principal value associated with switch $i$ is,
\begin{equation}
V_i^*=(1-\alpha_i^*)q_{i+1}.
\label{eq:switch-value}
\end{equation}
Let
\(
j^*\in\arg\max_{j\in[K-1]} V_j^*\) and
\(i^*=j^*+1,\)
and define the corresponding contract parameter by
\(
\alpha^*=\alpha_{j^*}^*.
\)
We refer to $(j^*,i^*)$ as the \emph{optimal pair}. Thus, the complete-information optimal linear contract is attained at the switching point $\alpha^*$ associated with the optimal pair.

\paragraph{Illustrative example.}
Consider three actions with
$(q_1,q_2,q_3)=(0,0.4,0.8)$ and
$(c_1,c_2,c_3)=(0,0.08,0.28)$.
Equation~\eqref{eq:switch} gives $\alpha_1^*=0.2$ and
$\alpha_2^*=0.5$. Although the utility lines of actions $1$ and $3$
intersect at $\alpha=0.35$, action $2$ lies above both at this point, so
this intersection does not change the best response.
Figure~\ref{fig:utility-geometry} illustrates the resulting agent and
principal utilities.

\subsection{Online learning setting}
\label{sec:learning-setting}

We now move to the online setting in which the action qualities
$q_1,\ldots,q_K$ are unknown to both the principal and the agent. The
interaction proceeds over rounds $t=\{1,2,\ldots\}$. At round $t$, the principal
offers a linear contract $\alpha_t\in[0,1]$, the agent selects an action
$A_t\in[K]$, and an outcome \(
Y_t\sim\operatorname{Bernoulli}(q_{A_t})
\) is realized. Both the selected action $A_t$ and the outcome $Y_t$ are
observed after the round. Consequently, information about $q_i$ is obtained
only on rounds in which action $i$ is selected.

\paragraph{Learning agent.}
The agent is an online stochastic-bandit learner seeking to maximize its
cumulative utility, or equivalently minimize regret relative to the utilities
induced by the sequence of contracts offered by the principal. We model the
agent using an upper-confidence-bound (UCB) rule. Let $N_i(t)$ denote the number of times action $i$ has been selected before
round $t$, and let $\widehat q_i(t)$ denote its empirical quality estimate.
For $N_i(t)>0$, define the confidence radius
\begin{equation}
\beta_i(t)
=
\min\left\{
1,\,
\sqrt{
\frac{\log(4K(N_i(t)+1)^2/\delta)}
     {2N_i(t)}
}
\right\},
\label{eq:ucb-radius}
\end{equation}
and the corresponding confidence interval
\begin{equation}
L_i(t)
=
\max\{0,\widehat q_i(t)-\beta_i(t)\},
\qquad
U_i(t)
=
\min\{1,\widehat q_i(t)+\beta_i(t)\}.
\label{eq:quality-bounds}
\end{equation}
For an unobserved action, we set $[L_i(t),U_i(t)]=[0,1]$; for the known
outside option, $[L_1(t),U_1(t)]=[0,0]$.

Given the contract $\alpha_t$, the agent selects
\begin{equation}
A_t
\in
\arg\max_{i\in[K]}
\left\{
\alpha_t U_i(t)-c_i
\right\}.
\label{eq:agent-ucb}
\end{equation}
Thus, the agent behaves optimistically with respect to its unknown action
qualities while accounting for the action costs it incurs.

Importantly, the agent is \emph{not} modeled as a forward-looking strategic
player. It does not choose a currently suboptimal action in order to alter
the principal's future contracts. This isolates
the coupled learning problem from the substantially richer problem of
dynamic strategic manipulation.

\paragraph{Learning principal.}
The principal faces the same unknown qualities $q_i$. These quantities
determine both the complete-information switching points in
Equation~\eqref{eq:switch} and the corresponding principal values in
Equation~\eqref{eq:switch-value}. Since the principal controls only the scalar
incentive $\alpha_t$, samples from a particular action can be obtained only
indirectly through the agent's responses.

Consequently, the feedback process is coupled. Even if the principal offers
the same contract at two different rounds, the agent may select different
actions as its confidence bounds evolve. The principal must therefore learn
which action is optimal to induce and where its inducing contract lies while
obtaining information only through the behavior of the simultaneously
learning agent.

\section{Adaptive Incentive Refinement}
\label{sec:method}

We propose \textsc{Adaptive Incentive Refinement} (AIR), which progressively
refines the incentive space to identify the complete-information optimal
action pair and then localizes its switching point.

\noindent\textbf{Assumptions.}  We impose the following structural condition on the action set.

\begin{assumption}[Ordered, non-dominated actions]
\label{ass:ordered}
Following Guruganesh et al.~\citep{guruganesh2024contracting}, we restrict
attention to non-dominated actions indexed so that
\[
0=c_1<c_2<\cdots<c_K,
\qquad
0=q_1<q_2<\cdots<q_K\leq1.
\]
Every action is the unique complete-information best response for some
$\alpha\in[0,1]$. Let $I_i^*$ denote the closure of the inducibility region of
action $i$, and assume
\[
w_{\min}:=\min_{i\in[K]}|I_i^*|>0.
\]
\end{assumption}

Assumption~\ref{ass:ordered} restricts attention to a menu of distinct
cost--quality tradeoffs. The exact qualities remain unknown, but known costs
and coarse prior information can be used to remove clearly redundant
alternatives. For example, language models may have known inference costs and
coarse capability information while their task-specific qualities remain
unknown~\citep{kaplan2020scaling,hoffmann2022training}.

\begin{remark}[Complete-information geometry]
\label{rem:geometry}
Under Assumption~\ref{ass:ordered}, complete-information best responses follow
the action ordering. Hence the only relevant boundaries are the consecutive
switching points in Equation~\eqref{eq:switch}, the inducibility regions are
given by Equation~\eqref{eq:inducibility-region}, and the principal's
complete-information optimum is obtained by maximizing the switch values in
Equation~\eqref{eq:switch-value}.
\end{remark}

\subsection{Overview and Interaction Procedure}
\label{sec:interact}

AIR proceeds in two stages. \textsc{AIR-I}
(Algorithm~\ref{alg:air-pair}) identifies the optimal adjacent action pair,
and \textsc{AIR-II} (Algorithm~\ref{alg:air-loc}) refines the corresponding
switching point to the desired accuracy. Both stages access the environment
only through \textsc{Interact}
(Algorithm~\ref{alg:interact}).

Each call to \textsc{Interact} corresponds to one round. Given an incentive
$\alpha\in[0,1]$, the agent selects the action with the largest optimistic
utility,
\(
A\in\arg\max_{i\in[K]}\{\alpha U_i-c_i\},
\)
and the selected action produces an outcome
$Y\sim\mathrm{Bernoulli}(q_A)$. The principal then observes both $A$ and $Y$.
The sample count and empirical quality estimate of the selected action are
updated, followed by its confidence radius and confidence bounds according to
Equations~\eqref{eq:ucb-radius}--\eqref{eq:quality-bounds}. All other action
statistics remain unchanged. The outside option has known quality $q_1=0$ and therefore requires no
sampling; throughout the algorithm we keep
$N_1=\widehat q_1=\beta_1=0$ and $[L_1,U_1]=[0,0]$.

Importantly, observing the selected action does not allow the principal to
choose which action is sampled. Hence, information about an action can be acquired only
indirectly by offering appropriate $\alpha$ under which the learning agent selects it.

\begin{algorithm}[t]
\small
\LinesNumbered
\caption{\textsc{Interact}$(\alpha)$}
\label{alg:interact}
\KwIn{Incentive $\alpha\in[0,1]$; current statistics
$(N_i,\widehat q_i,\beta_i,L_i,U_i)_{i\in[K]}$}

$A\leftarrow\arg\max_{i\in[K]}\{\alpha U_i-c_i\}$\;
\nllabel{line:int-choose}

$Y\sim\mathrm{Bernoulli}(q_A)$\;
\nllabel{line:int-outcome}

\If{$A\neq1$}{
    $N_A\leftarrow N_A+1$\;
    \nllabel{line:int-count}

    $\widehat q_A\leftarrow
    \dfrac{(N_A-1)\widehat q_A+Y}{N_A}$\;
    \nllabel{line:int-mean}

    Update $\beta_A$, $L_A$, and $U_A$\;
    \nllabel{line:int-update}
}
\end{algorithm}

\subsection{AIR-I: Pair Identification}
\label{sec:global}

AIR-I (Algorithm~\ref{alg:air-pair}) identifies the \emph{optimal adjacent action pair}
$(j^*,i^*)$, where $i^*=j^*+1$ and the associated switching point
 attains the largest complete-information principal value.
The algorithm maintains a set of candidate switches, equivalently candidate
adjacent action pairs, and eliminates those whose principal value can be
certified to be suboptimal.

A key difficulty is that the minimum inducibility width $w_{\min}$ is unknown.
Hence, the principal cannot choose in advance a grid fine enough to guarantee
sampling inside every relevant inducibility region. AIR-I therefore uses an
adaptive dyadic refinement scheme. It starts from a coarse grid over the
incentive space and progressively increases the resolution only as needed.
At the same time, confidence intervals over the unknown qualities yield
confidence intervals for the switching points and their principal values.
These intervals allow AIR-I to permanently eliminate suboptimal candidate
pairs and restrict future interaction to regions in which the remaining
relevant actions may still be induced.

Thus, the algorithm alternates between eliminating
certifiably suboptimal switches and refining the incentive grid until a single
candidate remains.
\begin{algorithm}[t]
\small
\LinesNumbered
\caption{\textsc{AIR-I: Optimal Pair Identification}}
\label{alg:air-pair}
\KwIn{Actions $[K]$, costs $\{c_i\}_{i=1}^K$, confidence $\delta$}
\KwOut{Pair $(\widehat j,\widehat i)$}
$N_1\leftarrow0$, $\widehat q_1\leftarrow0$, $\beta_1\leftarrow0$,
$[L_1,U_1]\leftarrow[0,0]$;
$N_i\leftarrow0$, $\widehat q_i\leftarrow0$, $\beta_i\leftarrow1$,
$[L_i,U_i]\leftarrow[0,1]$ for $i\ge2$;
$\mathcal C\leftarrow[K-1]$, $r\leftarrow1$, $e\leftarrow0$\;
\nllabel{line:pair-init}
\While{\nllabel{line:pair-while}$|\mathcal C|>1$}{
    Compute $\mathcal I_j$ for all $j\in[K-1]$, and
    $[\underline V_j,\overline V_j]$ for $j\in\mathcal C$\;
    \nllabel{line:pair-bounds}
    $\mathcal C\leftarrow
    \mathcal C\cap
    \{j:\overline V_j\ge
    \max_{k\in\mathcal C}\underline V_k\}$\;
    \nllabel{line:pair-candidate}
    \lIf{\nllabel{line:pair-break}$|\mathcal C|=1$}{\textbf{break}}
    $\mathcal A\leftarrow
    \bigcup_{j\in\mathcal C}\{j,j+1\}$ and compute
    $\mathcal P_i$ for $i\in\mathcal A$\;
    \nllabel{line:pair-relevant}
    $h_r\leftarrow2^{-r}$;
    $\mathbb D_r\leftarrow\{0,h_r,\ldots,1\}$;
    $n_r\leftarrow\lceil4^r\log(2K/\delta)\rceil$\;
    \nllabel{line:pair-stage}
    $\mathcal G\leftarrow
    \mathbb D_r\cap
    \bigcup_{i\in\mathcal A}\mathcal P_i$\;
    \nllabel{line:pair-grid}
    \If{\nllabel{line:pair-empty}$\mathcal G=\emptyset$}{
        $r\leftarrow r+1$; $e\leftarrow0$; \textbf{continue}\;
    }
    \ForEach{\nllabel{line:pair-sweep}$\alpha\in\mathcal G$}{
        $\textsc{Interact}(\alpha)$\;
    }
    $e\leftarrow e+1$\;
    \nllabel{line:pair-epoch}
    \If{\nllabel{line:pair-refine}$
        \max_{i\in\mathcal A}\beta_i\le h_r$
        \textbf{or}
        $e\ge n_r$}{
        $r\leftarrow r+1$; $e\leftarrow0$\;
    }
}
$\widehat j\leftarrow$ unique element of $\mathcal C$;
$\widehat i\leftarrow\widehat j+1$\;
\nllabel{line:pair-output}
\Return $(\widehat j,\widehat i)$\;
\nllabel{line:pair-return}
\end{algorithm}

\paragraph{Switching-point intervals.}
For $j\in[K-1]$, let
$\Delta c_j=c_{j+1}-c_j$. The true switching point
\[
\alpha_j^*
=
\frac{\Delta c_j}{q_{j+1}-q_j}
\]
depends on the unknown adjacent quality gap. On the confidence event, this
gap lies between $L_{j+1}(t)-U_j(t)$ and
$U_{j+1}(t)-L_j(t)$. We therefore define
$\mathcal I_j(t)
=
[\underline\alpha_j(t),\overline\alpha_j(t)]$, where
\begin{equation}
\underline\alpha_j(t)
=
\begin{cases}
\min\!\left\{
1,
\dfrac{\Delta c_j}
{U_{j+1}(t)-L_j(t)}
\right\},
&
U_{j+1}(t)>L_j(t),
\\[1mm]
0,
&
\text{otherwise},
\end{cases}
\label{eq:switch-lower}
\end{equation}
and
\begin{equation}
\overline\alpha_j(t)
=
\begin{cases}
\min\!\left\{
1,
\dfrac{\Delta c_j}
{L_{j+1}(t)-U_j(t)}
\right\},
&
L_{j+1}(t)>U_j(t),
\\[1mm]
1,
&
\text{otherwise}.
\end{cases}
\label{eq:switch-upper}
\end{equation}

The switching intervals are recomputed for every $j\in[K-1]$ at the beginning
of each epoch in line~\ref{line:pair-bounds}. This remains necessary even for
eliminated switches because the plausible region of a surviving action may
depend on a neighboring switch that is no longer a candidate.

\paragraph{Value intervals.}
The complete-information principal value associated with switch $j$ is
$V_j^*=(1-\alpha_j^*)q_{j+1}$. Since this quantity decreases with the switching
point and increases with $q_{j+1}$, Equation~\eqref{eq:switch-lower} and
Equation~\eqref{eq:switch-upper} yield
\begin{equation}
\underline V_j(t)
=
(1-\overline\alpha_j(t))L_{j+1}(t),
\qquad
\overline V_j(t)
=
(1-\underline\alpha_j(t))U_{j+1}(t).
\label{eq:value-confidence}
\end{equation}
These bounds are needed only for the switches that remain candidates and are
computed in line~\ref{line:pair-bounds}.

\paragraph{Candidate switches and permanent elimination.}
Let $\mathcal C_t$ denote the surviving candidate switches, with
$\mathcal C_0=[K-1]$. At each update, AIR-I retains only candidates whose
optimistic value is at least the largest pessimistic value among the current
candidate set:
\begin{equation}
\mathcal C_t
=
\mathcal C_{t-1}
\cap
\left\{
j:
\overline V_j(t)
\ge
\max_{k\in\mathcal C_{t-1}}
\underline V_k(t)
\right\}.
\label{eq:candidate-set}
\end{equation}
The update in line~\ref{line:pair-candidate} is permanent: once a switch is
removed, it is never reintroduced. On the anytime confidence event, this is
safe because a removed switch has optimistic value strictly below a certified
lower value of another surviving candidate. In particular, the optimal switch
$j^*$ is never eliminated.

If only one candidate remains, AIR-I terminates immediately on
line~\ref{line:pair-break}. Otherwise, the actions adjacent to the surviving
switches form the relevant set
\[
\mathcal A_t
=
\bigcup_{j\in\mathcal C_t}
\{j,j+1\}.
\] These are precisely the actions
whose qualities are needed to resolve the remaining candidate switching
points and values.

\paragraph{Plausible inducibility regions.}
The current switching-point intervals determine an outer region in which each
relevant action may still be induced. For an interior action $i$, define
\begin{equation}
\mathcal P_i(t)
=
[
\underline\alpha_{i-1}(t),
\overline\alpha_i(t)
],
\label{eq:plausible-region}
\end{equation}
with
$\mathcal P_1(t)=[0,\overline\alpha_1(t)]$ and
$\mathcal P_K(t)=[\underline\alpha_{K-1}(t),1]$.
On the confidence event,
\(
I_i^*\subseteq\mathcal P_i(t),
\)
so AIR-I never discards the true inducibility region of a relevant action.

\paragraph{Dyadic grids and adaptive refinement.}
At stage $r$, AIR-I uses spacing
$h_r=2^{-r}$, dyadic grid
$\mathbb D_r=\{0,h_r,2h_r,\ldots,1\}$, and epoch budget
$n_r=\lceil4^r\log(2K/\delta)\rceil$. The active incentive grid is
\begin{equation}
\mathcal G_t
=
\mathbb D_r
\cap
\bigcup_{i\in\mathcal A_t}
\mathcal P_i(t).
\label{eq:active-grid}
\end{equation}

If Equation~\eqref{eq:active-grid} contains no point at the current
resolution, line~\ref{line:pair-empty} refines the grid without interaction.
Otherwise, line~\ref{line:pair-sweep} offers every incentive in the active
grid once. We call one such sweep an \emph{epoch}.

After each epoch, AIR-I moves to the next dyadic stage if either every relevant
action has confidence radius at most the current grid spacing or the stage
budget is exhausted, as specified in line~\ref{line:pair-refine}. The
confidence condition avoids oversampling at a resolution coarser than the
current statistical uncertainty, while the budget condition prevents the
algorithm from remaining indefinitely at a resolution where some relevant
action is difficult to induce.

As information accumulates, the switching-point and value intervals shrink,
suboptimal candidate pairs are permanently eliminated, and the active grid
concentrates on the plausible inducibility regions of the actions adjacent to
the surviving pairs.

\begin{algorithm}[t]
\small
\LinesNumbered
\caption{\textsc{AIR-II: Incentive Localization}}
\label{alg:air-loc}
\KwIn{Pair $(\widehat j,\widehat i)$, current statistics, confidence $\delta$,
accuracy $\epsilon>0$}
\KwOut{Near-optimal incentive $\widehat\alpha$}
$s\leftarrow1$; $e\leftarrow0$;
$\mathcal A_{\rm loc}\leftarrow
\{\widehat j,\widehat i,\widehat i+1\}\cap[K]$\;
\nllabel{line:loc-actions}
\While{\nllabel{line:loc-while}true}{
    Recompute $\mathcal I_j$ for all $j\in[K-1]$, and compute
    $\mathcal P_i$ for $i\in\mathcal A_{\rm loc}$\;
    \nllabel{line:loc-bounds}
    \If{\nllabel{line:loc-stop}$
        |\mathcal I_{\widehat j}|\le\epsilon$
        \textbf{and}
        $(\widehat i=K$
        \textbf{or}
        $\overline\alpha_{\widehat j}
        <
        \underline\alpha_{\widehat j+1})$}{
        $\widehat\alpha
        \leftarrow
        \overline\alpha_{\widehat j}$;
        \Return $\widehat\alpha$\;
        \nllabel{line:loc-return}
    }
    $h_s\leftarrow2^{-s}$;
    $\mathbb D_s\leftarrow\{0,h_s,\ldots,1\}$;
    $n_s\leftarrow\lceil4^s\log(2K/\delta)\rceil$\;
    \nllabel{line:loc-stage}
    $\mathcal G_{\rm loc}
    \leftarrow
    \mathbb D_s
    \cap
    \bigcup_{i\in\mathcal A_{\rm loc}}
    \mathcal P_i$\;
    \nllabel{line:loc-grid}
    \If{\nllabel{line:loc-empty}$\mathcal G_{\rm loc}=\emptyset$}{
        $s\leftarrow s+1$; $e\leftarrow0$; \textbf{continue}\;
    }
    \ForEach{\nllabel{line:loc-sweep}$\alpha\in\mathcal G_{\rm loc}$}{
        $\textsc{Interact}(\alpha)$\;
    }
    $e\leftarrow e+1$\;
    \nllabel{line:loc-epoch}
    \If{\nllabel{line:loc-refine}$
        \max_{i\in\mathcal A_{\rm loc}}\beta_i\le h_s$
        \textbf{or}
        $e\ge n_s$}{
        $s\leftarrow s+1$; $e\leftarrow0$\;
    }
}
\end{algorithm}

\subsection{AIR-II: Incentive Localization}
\label{sec:local}

After AIR-I identifies $(\widehat j,\widehat i)$, with
$\widehat i=\widehat j+1$, AIR-II localizes the corresponding switching point
$\alpha_{\widehat j}^*$. It retains the statistics collected during AIR-I and
focuses on the local actions
\[
\mathcal A_{\rm loc}
=
\{\widehat j,\widehat i,\widehat i+1\}\cap[K].
\]
The first two determine the target switch, while $\widehat i+1$, when it
exists, determines the next switch and hence the right boundary of the
complete-information inducibility region of $\widehat i$.

\paragraph{Stopping rule.}
At each epoch, AIR-II recomputes the switching-point intervals and the
plausible regions of the local actions. It stops when
\begin{equation}
|\mathcal I_{\widehat j}(t)|\le\epsilon
\qquad\text{and}\qquad
\left(
\widehat i=K
\ \text{or}\
\overline\alpha_{\widehat j}(t)
<
\underline\alpha_{\widehat j+1}(t)
\right).
\label{eq:local-stop}
\end{equation}
It then returns
$\widehat\alpha=\overline\alpha_{\widehat j}$.
On the confidence event,
$\alpha_{\widehat j}^*\in\mathcal I_{\widehat j}$, so
\[
\alpha_{\widehat j}^*
\le
\widehat\alpha
\le
\alpha_{\widehat j}^*+\epsilon.
\]
When $\widehat i<K$, Equation~\eqref{eq:local-stop} further gives
$\widehat\alpha<\alpha_{\widehat j+1}^*$, placing the returned incentive
inside the complete-information inducibility region of $\widehat i$.

\paragraph{Local refinement.}
At stage $s$, AIR-II uses the dyadic grid
$\mathbb D_s=\{0,2^{-s},\ldots,1\}$ and restricts it to
\begin{equation}
\mathcal G_{\rm loc}(t)
=
\mathbb D_s
\cap
\bigcup_{i\in\mathcal A_{\rm loc}}
\mathcal P_i(t).
\label{eq:local-grid}
\end{equation}
Thus, plausible incentives are retained for every action needed to estimate
the target and next switching points. Each point in
$\mathcal G_{\rm loc}(t)$ is offered once through \textsc{Interact}. The grid
is refined when all local confidence radii are below the current spacing or
when the stage budget is exhausted. AIR-II therefore reuses the information
collected in AIR-I while concentrating subsequent exploration on the actions
needed for incentive localization.

Together, AIR-I and AIR-II identify the complete-information optimal adjacent
pair and return an $\epsilon$-accurate incentive within the optimal action's
complete-information inducibility region.

\section{Theoretical Guarantees}
\label{sec:theory}

We now establish the finite-sample guarantees of AIR. We first show that the
grid-sweeping procedure in AIR-I ensures sufficient exploration of every
relevant action, despite the fact that an action that is inducible under the
true qualities may not be selected under the agent's transient UCB estimates.
We then derive finite-time guarantees for identifying the optimal adjacent
action pair and localizing its switching point. Finally, we show that the
agent retains sublinear regret under the adaptive sequence of incentives
generated by the principal. Full proofs are provided in
Appendix~\ref{app:proofs}.

\subsection{Optimal-Pair Identification}
\label{sec:pair-theory}

The main difficulty in AIR-I is that inducibility under the true qualities does
not imply inducibility during learning. Although every retained action is
inducible under the complete-information model, the agent acts according to
upper confidence bounds. 

This is why AIR-I repeatedly sweeps over an active grid instead of offering a
single incentive many times.  Once the grid is sufficiently fine, every
relevant action has grid points lying strictly inside its true inducibility
region. The algorithm need not force every relevant action to be selected at
every grid point. Instead, if a relevant action is repeatedly blocked, the
blocking action is itself sampled and its uncertainty decreases. Repeated
sweeps therefore either sample the desired action or remove the uncertainty
preventing it from being selected.

\begin{lemma}[Sampling of relevant actions]
\label{lem:persistent-sampling}
With probability at least $1-\delta$, once
\(
h_r\le \frac{w_{\min}}{4},
\)
every relevant action $a$ has at least one grid point in the middle half of
its true inducibility region $I_a^*$. At any such point, the agent either
selects $a$ or selects an action $A$ satisfying
\[
\beta_A
\ge
\frac{w_{\min}\Delta_q}{8}.
\]
where \(
\Delta_q
:=
\min_{i\in[K-1]}(q_{i+1}-q_i)>0.
\) Hence, the total number of optimistic blocking selections is at most
\[
\widetilde O\!\left(
\frac{K}{w_{\min}^2\Delta_q^2}
\right).
\]
\end{lemma}

\begin{proof}[Proof sketch]
Consider a grid point in the middle half of $I_a^*$. Under the true qualities,
action $a$ has a utility margin of order $w_{\min}\Delta_q$ over competing
actions. On the anytime confidence event, which holds with probability at
least $1-\delta$, another action can be selected by the UCB rule only if its
optimistic estimate is large enough to overcome this margin. This requires
its confidence radius to be at least $w_{\min}\Delta_q/8$. Every such
selection produces an additional sample of the blocking action and therefore
reduces its confidence radius. Summing the number of selections possible
before all such radii fall below this threshold gives the stated bound.
\end{proof}

We now bound the number of interactions required to
identify the optimal adjacent pair.

\begin{theorem}[Optimal-pair identification]
\label{thm:pair-identification}
Let
\[
\Delta_q
:=
\min_{i\in[K-1]}(q_{i+1}-q_i)>0,
\qquad
\Delta_P
:=
V_{j^*}^*
-
\max_{j\neq j^*}V_j^*
>0,
\]
where $j^*$ is the unique optimal switch and $i^*=j^*+1$. Under
Assumption~\ref{ass:ordered}, with probability at least $1-\delta$,
AIR-I returns $(j^*,i^*)$ after
\[
\tau_{\mathrm{pair}}
=
\widetilde O\!\left(
\frac{K}
{w_{\min}\Delta_q^2
\min\{w_{\min},\Delta_P\}^2}
\right)
\]
interactions.
\end{theorem}

\begin{proof}[Proof sketch]
On the anytime confidence event, the optimal switch $j^*$ is never eliminated.
If a suboptimal switch remains in the candidate set, then its optimistic
principal value still overlaps the pessimistic value of another surviving
candidate. The elimination argument in Appendix~\ref{app:proofs} shows that
this is possible only if at least one action adjacent to a surviving pair has
confidence radius larger than
\(
\varepsilon^*
=
\frac{\Delta_q\Delta_P}{26}.
\)

Because elimination is permanent, such a bottleneck action remains relevant
through all preceding epochs. Once the dyadic grid reaches resolution
$h_r\le w_{\min}/4$, Lemma~\ref{lem:persistent-sampling} guarantees that each
relevant action is either sampled directly or blocked only a finite number of
times by sufficiently uncertain actions. Combining this sampling guarantee
with the number of grid points visited across dyadic stages yields
\[
\widetilde O\!\left(
\frac{1}
{w_{\min}\Delta_q^2\Delta_P^2}
+
\frac{K}
{w_{\min}^3\Delta_q^2}
\right)
\]
interactions before all suboptimal switches are eliminated, which implies the
stated bound.
\end{proof}

\subsection{Incentive Localization}
\label{sec:localization-theory}

Once AIR-I identifies the optimal pair, AIR-II restricts attention to the
local geometry around its switching point and continues refining the relevant
quality estimates.
\begin{theorem}[Incentive localization]
\label{thm:incentive-localization}
Let
\[
\Delta_q
:=
\min_{i\in[K-1]}(q_{i+1}-q_i)>0,
\qquad
m_\epsilon
:=
\min\left\{
\epsilon,\frac{w_{\min}-\epsilon}{2}
\right\},
\]
and fix $0<\epsilon<w_{\min}$. Under the conditions of
Theorem~\ref{thm:pair-identification}, with probability at least $1-\delta$,
AIR-II returns an incentive $\widehat\alpha$ satisfying
\[
\alpha^*
\le
\widehat\alpha
\le
\alpha^*+\epsilon,
\]
with $\widehat\alpha$ lying in the complete-information inducibility region
of $i^*$. The number of additional interactions is at most
\[
\tau_\epsilon
=
\widetilde O\!\left(
\frac{K}
{w_{\min}\Delta_q^2m_\epsilon^2}
\right).
\]
\end{theorem}

\begin{proof}[Proof sketch]
On the anytime confidence event, once every local action has confidence radius
at most
\(
\eta
=
\frac{3\Delta_q}{32}m_\epsilon,
\)
the confidence interval around the optimal switching point has width at most
$\epsilon$, while the next switching boundary is sufficiently separated to
certify that the returned incentive still induces $i^*$. AIR-II uses the same
dyadic refinement and local sweeping mechanism as AIR-I, so the sampling
argument of Lemma~\ref{lem:persistent-sampling}, together with the
corresponding grid-counting argument, yields the stated interaction bound.
\end{proof}

The localization result immediately implies a principal-utility guarantee.

\begin{corollary}[Principal utility]
\label{cor:principal-value}
Under the conditions of Theorem~\ref{thm:incentive-localization}, with
probability at least $1-\delta$,
\[
V(\widehat\alpha)
\ge
V(\alpha^*)-\epsilon,
\]
where $V(\alpha)$ denotes the principal's utility under the
complete information best response.
\end{corollary}

\begin{proof}[Proof sketch]
Both $\alpha^*$ and $\widehat\alpha$ lie in the inducibility region of $i^*$,
where
\(
V(\alpha)
=
(1-\alpha)q_{i^*}.
\)
Since
$\widehat\alpha-\alpha^*\le\epsilon$
and $q_{i^*}\le1$, the principal's utility loss is at most $\epsilon$.
\end{proof}

\begin{figure}[t]
\centering
\begin{tikzpicture}
\begin{axis}[
    airplot,
    width=\columnwidth,
    height=5.2cm,
    xlabel={Minimum inducibility width $w_{\min}$},
    ylabel={Total samples ($\times 10^6$)},
    xmin=0.079, xmax=0.136,
    ymin=0, ymax=16,
    xtick={0.08,0.09,0.10,0.11,0.12,0.13},
    ytick={0,2,4,6,8,10,12,14,16},
    scaled x ticks=false,
    xticklabel style={
        /pgf/number format/fixed,
        /pgf/number format/precision=2
    },
    legend style={
        font=\scriptsize,
        draw=none,
        at={(0.5,1.03)},
        anchor=south,
        legend columns=2
    },
    grid=major,
    grid style={gray!20},
]

\addplot[name path=optlower, draw=none, forget plot]
coordinates {
(0.0813,9.1852)
(0.0842,8.4130)
(0.0870,7.7478)
(0.0896,7.6146)
(0.0925,7.0064)
(0.0950,6.5201)
(0.0979,6.0888)
(0.1006,5.6299)
(0.1034,5.5175)
(0.1061,5.0527)
(0.1089,4.7007)
(0.1117,4.3976)
(0.1144,4.2021)
(0.1172,3.9433)
(0.1199,3.4971)
(0.1227,3.1634)
(0.1254,2.7438)
(0.1282,2.5331)
(0.1309,2.3171)
(0.1337,2.1556)
};

\addplot[name path=optupper, draw=none, forget plot]
coordinates {
(0.0813,15.1408)
(0.0842,14.2456)
(0.0870,12.5174)
(0.0896,12.0666)
(0.0925,11.3279)
(0.0950,10.7680)
(0.0979,9.9611)
(0.1006,9.1468)
(0.1034,8.3722)
(0.1061,7.6259)
(0.1089,7.0251)
(0.1117,6.4098)
(0.1144,6.0946)
(0.1172,5.5812)
(0.1199,5.1878)
(0.1227,4.6952)
(0.1254,4.3606)
(0.1282,4.0119)
(0.1309,3.6808)
(0.1337,3.3113)
};

\addplot[
    fill=blue!18,
    draw=none,
    forget plot
] fill between[of=optlower and optupper];

\addplot[name path=elselower, draw=none, forget plot]
coordinates {
(0.0814,0.7663)
(0.0842,0.7815)
(0.0868,0.8536)
(0.0896,0.8502)
(0.0923,0.8604)
(0.0951,0.8721)
(0.0979,0.9226)
(0.1006,0.9779)
(0.1034,1.0471)
(0.1061,1.0766)
(0.1089,1.1376)
(0.1115,1.1575)
(0.1144,1.3162)
(0.1170,1.2973)
(0.1198,1.4453)
(0.1226,1.4876)
(0.1254,1.5829)
(0.1281,1.6607)
(0.1308,1.8484)
(0.1336,1.9013)
};

\addplot[name path=elseupper, draw=none, forget plot]
coordinates {
(0.0814,2.3152)
(0.0842,2.3412)
(0.0868,2.3858)
(0.0896,2.3610)
(0.0923,2.3526)
(0.0951,2.4888)
(0.0979,2.5707)
(0.1006,2.5334)
(0.1034,2.6663)
(0.1061,2.6657)
(0.1089,2.8062)
(0.1115,2.7822)
(0.1144,2.8511)
(0.1170,2.9515)
(0.1198,3.1199)
(0.1226,3.0530)
(0.1254,3.0125)
(0.1281,3.0520)
(0.1308,3.0741)
(0.1336,2.9955)
};

\addplot[
    fill=orange!20,
    draw=none,
    forget plot
] fill between[of=elselower and elseupper];

\addplot[
    blue!75!black,
    thick,
    mark=*,
    mark size=1pt
] coordinates {
(0.0813,11.9966)
(0.0842,10.8144)
(0.0870,10.1143)
(0.0896,10.0078)
(0.0925,9.3261)
(0.0950,8.5691)
(0.0979,8.1452)
(0.1006,7.3246)
(0.1034,6.9335)
(0.1061,6.3687)
(0.1089,5.9394)
(0.1117,5.4863)
(0.1144,5.1175)
(0.1172,4.7077)
(0.1199,4.2889)
(0.1227,3.9229)
(0.1254,3.4909)
(0.1282,3.2525)
(0.1309,2.9155)
(0.1337,2.6404)
};
\addlegendentry{$w_{\min}$ at optimal action}

\addplot[
    orange!85!black,
    thick,
    mark=square*,
    mark size=1pt
] coordinates {
(0.0814,1.3122)
(0.0842,1.3297)
(0.0868,1.4251)
(0.0896,1.3991)
(0.0923,1.4432)
(0.0951,1.4301)
(0.0979,1.5271)
(0.1006,1.6145)
(0.1034,1.6924)
(0.1061,1.6823)
(0.1089,1.8176)
(0.1115,1.7704)
(0.1144,1.9214)
(0.1170,1.9554)
(0.1198,2.1153)
(0.1226,2.2050)
(0.1254,2.2084)
(0.1281,2.2478)
(0.1308,2.3843)
(0.1336,2.4239)
};
\addlegendentry{$w_{\min}$ elsewhere}

\end{axis}
\end{tikzpicture}

\caption{Sample complexity of AIR versus $w_{\min}$ and its
location relative to the optimal action. }
\Description{Median sample complexity and interquartile
ranges by the location of $w_{\min}$.}

\label{fig:air-wmin-location}
\end{figure}
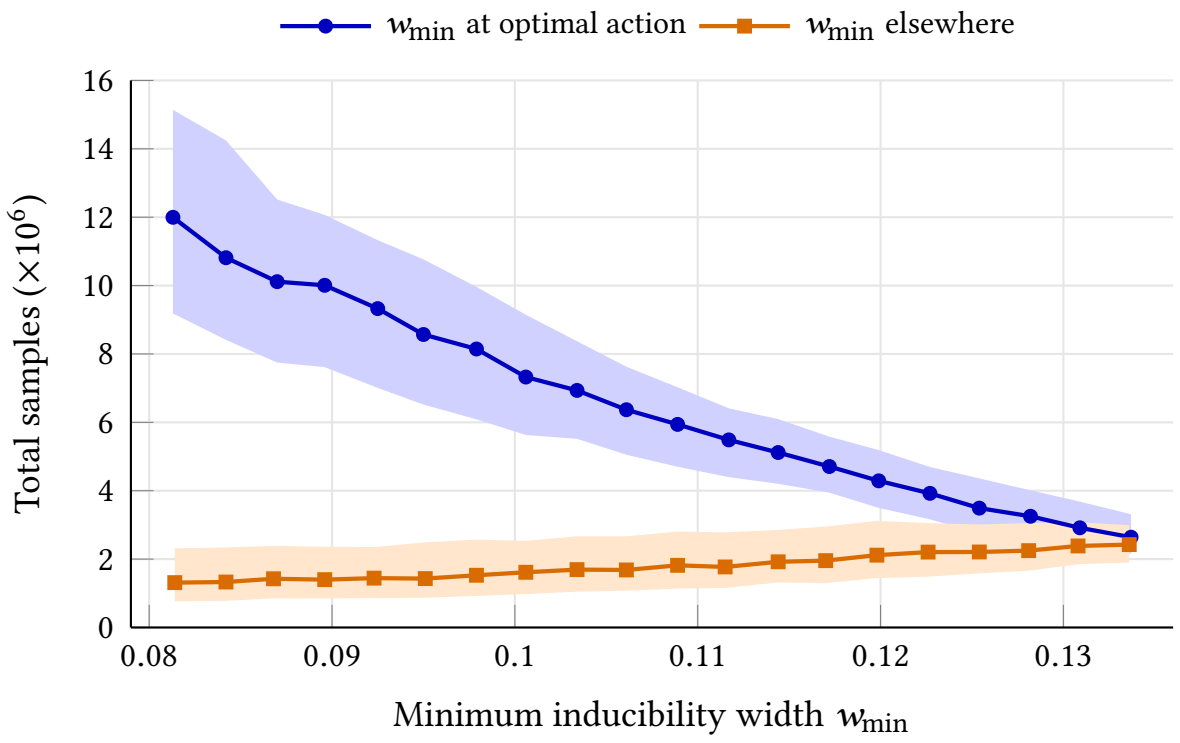

\subsection{Agent Regret}
\label{sec:agent-regret}

 We finally show that the agent remains a
no-regret learner under the adaptive sequence of incentives generated by AIR. For incentives $\alpha_1,\ldots,\alpha_T$, define
\[
R_A(T)
=
\sum_{t=1}^T
\left[
\max_{i\in[K]}
\{\alpha_tq_i-c_i\}
-
(\alpha_tq_{A_t}-c_{A_t})
\right].
\]

\begin{theorem}[Agent regret]
\label{thm:agent-regret}
For any possibly adaptive incentive sequence
$\alpha_1,\alpha_2,\ldots\in[0,1]$, if the agent follows the UCB rule in
Equation~\eqref{eq:agent-ucb}, then with probability at least $1-\delta$,
simultaneously for all $T\ge1$,
\[
R_A(T)
=
O\!\left(
\sqrt{KT\log\frac{KT}{\delta}}
\right).
\]
\end{theorem}

\begin{proof}[Proof sketch]
On the anytime confidence event, the UCB choice rule implies that the
instantaneous regret at round $t$ is at most $2\beta_{A_t}$. Summing these
confidence radii over the number of samples of each action and applying the
standard $\sqrt{N}$ summation bound together with Cauchy--Schwarz gives the
result.
\end{proof}

\pgfplotsset{
  airplot/.style={
    width=0.88\columnwidth,
    height=5.0cm,
    ylabel={Total samples ($\times 10^6$)},
    minor tick num=0,
    grid=major,
    grid style={gray!20},
    legend style={
      font=\tiny,
      draw=none,
      at={(0.5,1.02)},
      anchor=south,
      legend columns=2,
      /tikz/every even column/.append style={column sep=4pt}
    },
    legend cell align=left,
    tick label style={font=\scriptsize},
    label style={font=\footnotesize},
  },
}

\section{Experiments}
\label{sec:experiments}

We empirically evaluate AIR's sample complexity, examining its
dependence on the principal-value gap, the minimum inducibility
width and its location, and the allocation of interactions
between identification and localization. We also assess
performance across interaction budgets and compare AIR with
fixed-grid baselines.

\begin{figure}[t]
\centering
\begin{tikzpicture}
\begin{axis}[
    airplot,
    width=\columnwidth,
    height=5.2cm,
    xlabel={Principal-value gap $\Delta_P$},
    ylabel={Total samples ($\times 10^6$)},
    xmin=0.035, xmax=0.265,
    ymin=0, ymax=5.2,
    xtick={0.05,0.10,0.15,0.20,0.25},
    ytick={0,1,2,3,4,5},
    legend style={
        font=\scriptsize,
        draw=none,
        at={(0.5,1.03)},
        anchor=south,
        legend columns=2
    },
    grid=major,
    grid style={gray!20},
]

\addplot[
    name path=lower,
    draw=none,
    forget plot
] coordinates {
    (0.0443,2.2444)
    (0.0556,1.7985)
    (0.0664,1.3065)
    (0.0774,1.0097)
    (0.0883,0.8364)
    (0.0990,0.7257)
    (0.1099,0.6314)
    (0.1209,0.5228)
    (0.1314,0.4813)
    (0.1427,0.4510)
    (0.1530,0.4024)
    (0.1645,0.3647)
    (0.1750,0.3956)
    (0.1868,0.2637)
    (0.1989,0.3104)
    (0.2086,0.3187)
    (0.2198,0.2628)
    (0.2260,0.2461)
    (0.2444,0.2957)
    (0.2549,0.2321)
};

\addplot[
    name path=upper,
    draw=none,
    forget plot
] coordinates {
    (0.0443,4.8746)
    (0.0556,4.4128)
    (0.0664,3.7922)
    (0.0774,3.2755)
    (0.0883,2.7385)
    (0.0990,2.3689)
    (0.1099,1.7943)
    (0.1209,1.1526)
    (0.1314,1.0146)
    (0.1427,0.8105)
    (0.1530,0.7124)
    (0.1645,0.6464)
    (0.1750,0.6218)
    (0.1868,0.5004)
    (0.1989,0.4662)
    (0.2086,0.5032)
    (0.2198,0.3647)
    (0.2260,0.3660)
    (0.2444,0.3355)
    (0.2549,0.3213)
};

\addplot[
    fill=gray!25,
    draw=none,
    area legend
] fill between[of=lower and upper];
\addlegendentry{Interquartile range}

\addplot[
    black,
    thick,
    mark=*,
    mark size=1.1pt
] coordinates {
    (0.0443,3.2266)
    (0.0556,2.9940)
    (0.0664,2.3845)
    (0.0774,1.8490)
    (0.0883,1.4718)
    (0.0990,1.2432)
    (0.1099,0.9768)
    (0.1209,0.7395)
    (0.1314,0.6995)
    (0.1427,0.6047)
    (0.1530,0.5574)
    (0.1645,0.4859)
    (0.1750,0.5186)
    (0.1868,0.3915)
    (0.1989,0.3845)
    (0.2086,0.3824)
    (0.2198,0.3400)
    (0.2260,0.3478)
    (0.2444,0.3280)
    (0.2549,0.2825)
};
\addlegendentry{Median}

\end{axis}
\end{tikzpicture}

\caption{Total sample complexity of AIR versus the
principal-value gap $\Delta_P$.}
\Description{Median total sample complexity with interquartile
range as a function of the principal-value gap.}
\label{fig:air-deltaP}
\end{figure}
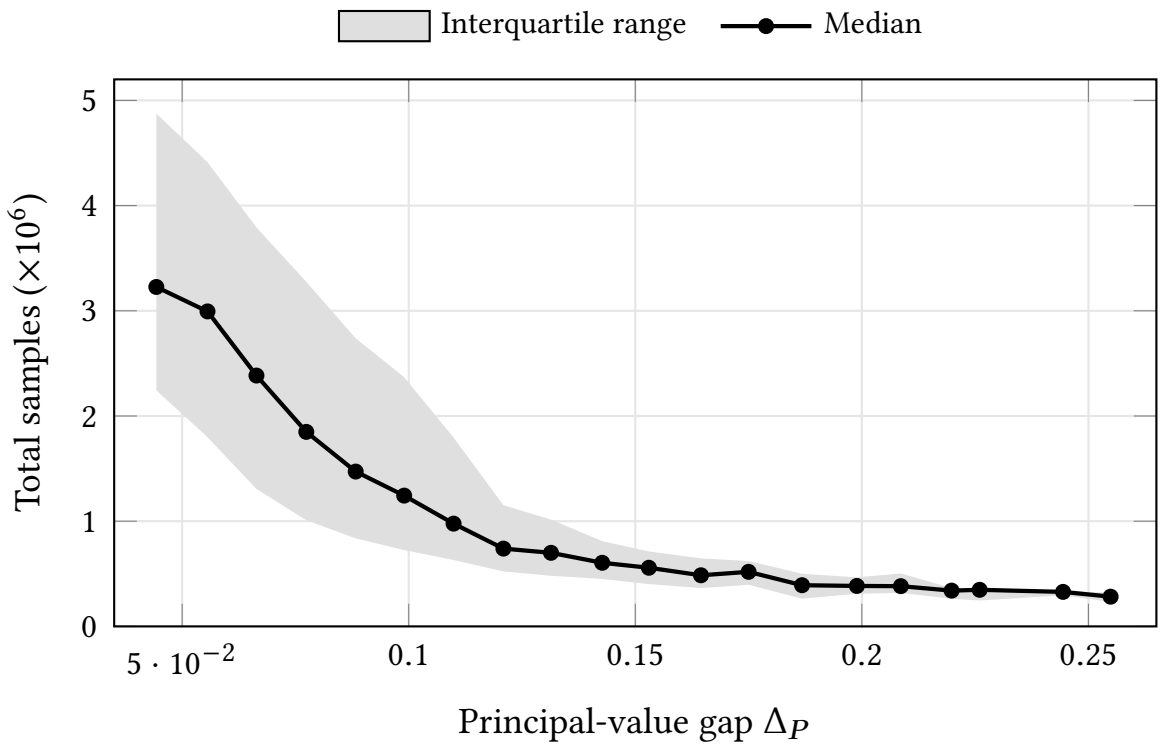

\paragraph{Experimental setup.}
We evaluate AIR on $50{,}000$ synthetic instances with $K=7$ actions, including an outside option with $q_1=c_1=0$. The instances are constructed to exhibit substantial variation in the principal-value gap $\Delta_P$, the minimum inducibility width $w_{\min}$, and the minimum adjacent quality gap $\Delta_q$, while satisfying the structural assumptions of our analysis and allowing different optimal action pairs across instances. We run AIR exactly as specified in Algorithms~\ref{alg:air-pair} and~\ref{alg:air-loc}, with confidence level $\delta=0.1$ and AIR-II accuracy $\epsilon=0.05$. For each instance, we record the interactions used by AIR-I, AIR-II, and their total, and verify whether the optimal pair is correctly identified and whether the returned incentive satisfies $\alpha^*\le\widehat\alpha\le\alpha^*+\epsilon$. 

\paragraph{Sample complexity and minimum inducibility width.}
Figure~\ref{fig:air-wmin-location} shows how AIR's sample complexity
varies with $w_{\min}$ and its location. When the narrowest region
belongs to the optimal action, sample complexity is substantially
higher but decreases sharply as $w_{\min}$ increases. In contrast,
when $w_{\min}$ occurs elsewhere, sample complexity remains much
lower. This suggests that the optimal action's inducibility width
plays a greater role in learning difficulty, as narrower optimal
regions make it harder to obtain informative observations and
localize the optimal contract.

\paragraph{Sample complexity and principal-value gap.}
Figure~\ref{fig:air-deltaP} shows that AIR's sample complexity
decreases as the principal-value gap $\Delta_P$ increases.
Smaller gaps require more accurate estimates to distinguish
the optimal switch from competing candidates, delaying
elimination and increasing the number of interactions.
This trend is consistent with Theorem~\ref{thm:pair-identification}.

\begin{figure}[t]
\centering
\begin{tikzpicture}
\begin{axis}[
    airplot,
    width=\columnwidth,
    height=5.0cm,
    xmin=0.8, xmax=5.2,
    ymin=0, ymax=70,
    xlabel={Fixed-grid spacing $h$},
    ylabel={Instances identified and localized (\%)},
    xtick={1,2,3,4,5},
    xticklabels={0.3,0.2,0.1,0.025,0.0125},
    xticklabel style={font=\scriptsize},
    yticklabel style={font=\scriptsize},
    label style={font=\footnotesize},
    ytick={0,10,20,30,40,50,60,70},
    ymajorgrids=true,
    xmajorgrids=false,
    grid style={gray!20},
    axis lines*=left,
    legend style={
        font=\scriptsize,
        draw=none,
        at={(0.03,0.03)},
        anchor=south west,
        legend columns=1
    },
]

\addplot[
    blue!75!black,
    thick,
    mark=*,
    mark size=1.5pt
] coordinates {
    (1,20.894)
    (2,49.636)
    (3,59.666)
    (4,61.686)
    (5,61.796)
};
\addlegendentry{Fixed-grid AIR}

\addplot[
    blue!75!black,
    thick,
    dashed,
    no marks
] coordinates {
    (0.8,61.83)
    (5.2,61.83)
};
\addlegendentry{Adaptive AIR (61.83\%)}

\end{axis}
\end{tikzpicture}

\caption{AIR versus fixed-grid baselines requiring knowledge
of $w_{\min}$ to choose $h$.}
\Description{AIR matches sufficiently fine fixed-grid baselines
without requiring prior knowledge of $w_{\min}$.}
\label{fig:grid-ablation}
\end{figure}
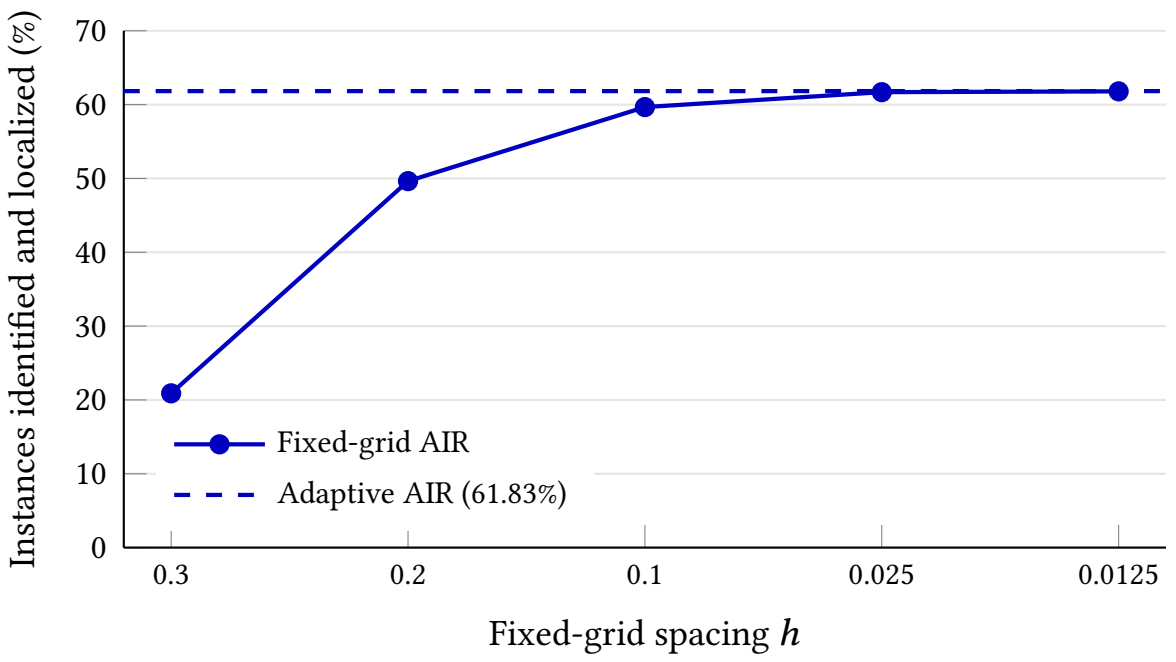

\paragraph{Comparison with fixed-grid baselines.}
We compare AIR with fixed-grid baselines that require prior
knowledge of $w_{\min}$ to select an appropriate grid
resolution. Figure~\ref{fig:grid-ablation} shows that finer
grids improve the fraction of instances successfully
identified and localized within $3.3\times10^6$
interactions. AIR achieves a success rate of 61.83\%,
comparable to the finest fixed grid (61.80\%), without
requiring prior knowledge of $w_{\min}$.

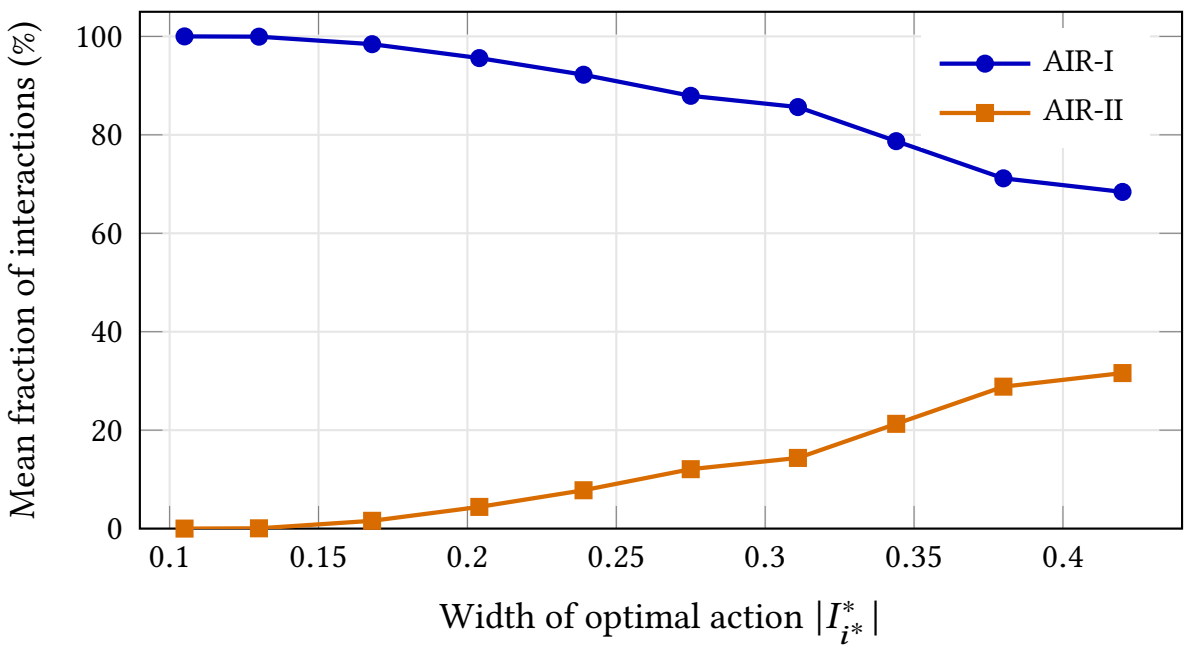
\begin{figure}[t]
\centering
\begin{tikzpicture}
\begin{axis}[
    airplot,
    width=\columnwidth,
    height=5.0cm,
    xmin=0.09, xmax=0.44,
    ymin=0, ymax=105,
    xlabel={Width of optimal action $|I_{i^*}^*|$},
    ylabel={Mean fraction of interactions (\%)},
    xtick={0.1,0.15,0.2,0.25,0.3,0.35,0.4},
    ytick={0,20,40,60,80,100},
    grid=major,
    grid style={gray!20},
    legend style={
        font=\scriptsize,
        draw=none,
        at={(0.97,0.97)},
        anchor=north east,
        legend columns=1
    },
]

\addplot[
    blue!75!black,
    thick,
    mark=*,
    mark size=1.3pt
] coordinates {
    (0.105,100.000)
    (0.130,99.944)
    (0.168,98.419)
    (0.204,95.594)
    (0.239,92.210)
    (0.275,87.928)
    (0.311,85.642)
    (0.344,78.715)
    (0.380,71.164)
    (0.420,68.401)
};
\addlegendentry{AIR-I}

\addplot[
    orange!85!black,
    thick,
    mark=square*,
    mark size=1.3pt
] coordinates {
    (0.105,0.000)
    (0.130,0.056)
    (0.168,1.581)
    (0.204,4.406)
    (0.239,7.790)
    (0.275,12.072)
    (0.311,14.358)
    (0.344,21.285)
    (0.380,28.836)
    (0.420,31.599)
};
\addlegendentry{AIR-II}

\end{axis}
\end{tikzpicture}

\caption{Mean fraction of interactions allocated to AIR-I
and AIR-II as a function of the optimal action's inducibility
width.}
\Description{Phase-wise interaction allocation of AIR.
AIR-I dominates for narrow optimal-action intervals,
while the fraction allocated to AIR-II increases as
the optimal-action width grows.}
\label{fig:air-phase-allocation}
\end{figure}

\paragraph{Phase-wise interaction allocation.}
Figure~\ref{fig:air-phase-allocation} shows the fraction
of interactions allocated to AIR-I and AIR-II as the
optimal-action inducibility width varies. AIR-I accounts
for 97.89\% of interactions on average, while AIR-II
requires no additional samples in 92.79\% of instances.
This suggests that observations collected during pair
identification often suffice for contract localization,
reducing the need for further exploration.

\begin{figure}[t]
\centering
\begin{tikzpicture}
\begin{axis}[
    airplot,
    width=\columnwidth,
    height=5.0cm,
    xmin=0, xmax=30,
    ymin=0, ymax=105,
    xlabel={Interaction budget $B$ ($\times 10^6$)},
    ylabel={Instances completed (\%)},
    xtick={0,5,10,15,20,25,30},
    ytick={0,20,40,60,80,100},
    grid=major,
    grid style={gray!20},
    legend style={
        font=\scriptsize,
        draw=none,
        at={(0.97,0.05)},
        anchor=south east
    },
]

\addplot[
    blue!75!black,
    thick,
    smooth,
    no marks
] coordinates {
    (0,0)
    (0.5,2.16)
    (1.0,11.90)
    (2.0,33.81)
    (3.3,61.83)
    (5.0,82.84)
    (10.0,97.35)
    (20.0,99.94)
    (30.0,100.00)
};
\addlegendentry{Adaptive AIR}

\end{axis}
\end{tikzpicture}

\caption{Percentage of instances in which AIR completes
optimal-pair identification and contract localization
within interaction budget $B$.}
\Description{Cumulative percentage of instances completing
AIR identification and localization as the interaction
budget increases from zero to 30 million.}
\label{fig:air-ecdf}
\end{figure}
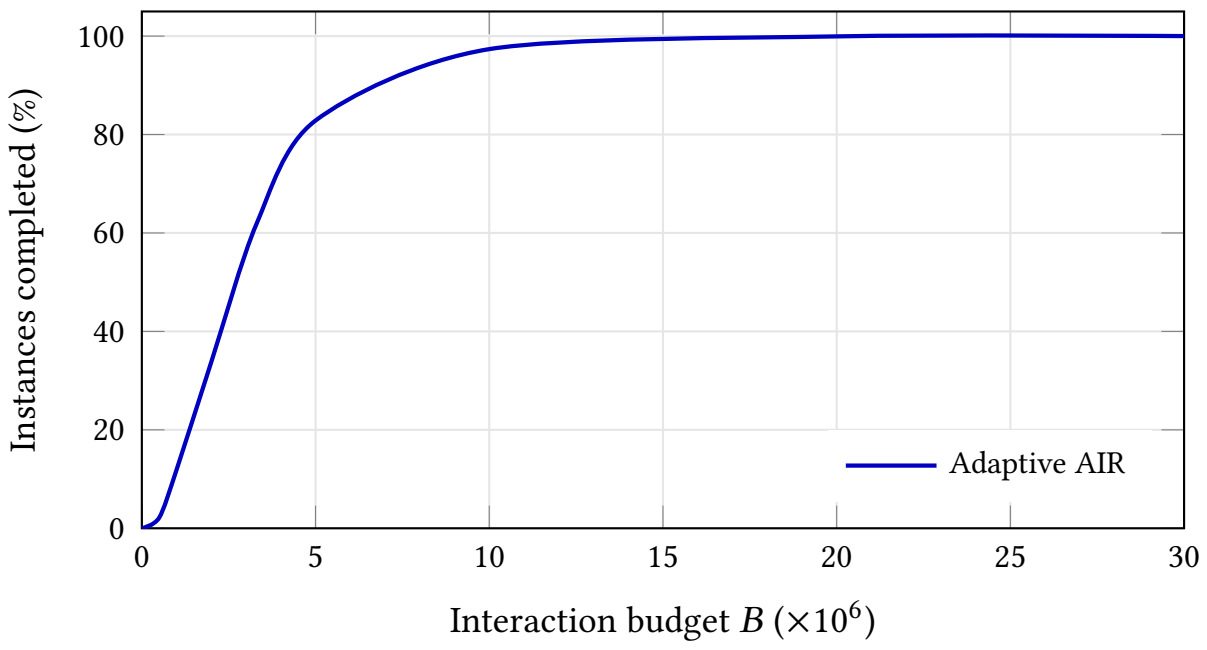

\paragraph{Identification and localization efficiency.}
Figure~\ref{fig:air-ecdf} shows the percentage of instances
in which AIR completes optimal-pair identification and
contract localization within a given interaction budget.
AIR completes both tasks in 61.83\% of instances within
$3.3\times10^6$ interactions and 97.35\% within
$10^7$ interactions, demonstrating reliable finite-sample
identification and localization.

We provide additional experiments in Appendix~\ref{app:expt} examining the principal utility loss of the returned contract,
and performance in instances containing
non-inducible actions.

\section{Conclusion}
\label{sec:conclusion}

We studied repeated linear contracting under joint learning, where action costs are known but action qualities are initially unknown to both the principal and the agent. The principal controls only a scalar outcome-contingent incentive, while observing the selected action and realized outcome. We showed that AIR can identify the complete-information optimal adjacent action pair and then localize its switching point to any prescribed accuracy. Under the stated separation and inducibility conditions, the resulting incentive lies in the optimal action's inducibility region with high probability, while the learning agent retains sublinear regret.

\noindent\textbf{Future Work.} Our analysis relies on the ordered inducibility structure in which every action appears on the complete-information upper envelope with positive inducibility width. A natural extension is to allow non-inducible actions. The principal would then need to learn not only the relevant switching points, but also which actions belong to the upper envelope. This is challenging because a non-inducible action may be statistically difficult to distinguish from an action with a very narrow inducibility region.

Next, AIR uses the observed action to associate each outcome with the action that generated it and to maintain action-specific quality estimates. If only the outcome is observed, the principal must additionally infer the latent action while the agent's behavior is itself changing over time.

 Finally, forward-looking strategic agents may deliberately alter their behavior to influence future incentives, rather than simply learning to maximize their current utility. Extending AIR to these settings would provide a more general framework for contracting under endogenous and strategic feedback.

\bibliographystyle{ACM-Reference-Format} 
\bibliography{references}

\appendix

\section{Full Proofs}
\label{app:proofs}

\subsection{Notation and Confidence Event}
\label{app:notation}

Throughout, Assumption~\ref{ass:ordered} holds.
For the pair-identification results, we additionally assume that
the complete-information optimal switch $j^*$ is unique, so that
$\Delta_P>0$. Action $1$ is the
outside option with $q_1=c_1=0$. We write $f_i(\alpha)=\alpha q_i-c_i$ for the
expected utility of the agent under action $i$. Let
\[
\alpha_j^*
=
\frac{c_{j+1}-c_j}{q_{j+1}-q_j},
\qquad
V_j^*
=
(1-\alpha_j^*)q_{j+1}.
\]
Let $I_i^*=[\alpha_{i-1}^*,\alpha_i^*]$ denote the closure of the
complete-information inducibility region, with
$\alpha_0^*=0$ and $\alpha_K^*=1$, and define
\[
w_i=|I_i^*|,
\qquad
w_{\min}=\min_i w_i,
\qquad
\Delta_q=\min_i(q_{i+1}-q_i).
\]
Let $j^*$ denote the unique optimal switch, $i^*=j^*+1$, and
\[
\Delta_P
=
V_{j^*}^*
-
\max_{j\neq j^*}V_j^*.
\]

Under principal-favoring tie-breaking, the true best-response region of
$i<K$ is $[\alpha_{i-1}^*,\alpha_i^*)$; using its closure does not affect
its width or the arguments below.

For $i\ge2$, let $\widehat q_{i,n}$ be the empirical mean after $n$
observations of action $i$, and define
\begin{equation}
\beta(n)
=
\min\left\{
1,\,
\sqrt{
\frac{\log(4K(n+1)^2/\delta)}{2n}
}
\right\},
\qquad
\beta(0)=1.
\label{eq:supp-beta}
\end{equation}
For the outside option, $\beta_1=0$ and $L_1=U_1=0$.

\begin{definition}[Confidence event]
Let $\mathcal E$ be the event that
$|\widehat q_{i,n}-q_i|\le\beta(n)$ for every $i\ge2$ and every $n\ge1$.
\end{definition}

On $\mathcal E$,
\begin{equation}
\begin{aligned}
U_i-q_i &\le 2\beta_i,\\
q_i-L_i &\le 2\beta_i,\\
U_i-L_i &\le 2\beta_i.
\end{aligned}
\label{eq:twobeta}
\end{equation}

\begin{lemma}[Uniform confidence]
\label{lem:event}
$\Pr(\mathcal E)\ge1-\delta/3$.
\end{lemma}

\begin{proof}
Use independent reward tapes
$Y_{i,1},Y_{i,2},\ldots\sim\mathrm{Bernoulli}(q_i)$ for each action.
The $n$-th observation of action $i$ is then $Y_{i,n}$, irrespective of
the adaptive contract sequence. Hence Hoeffding's inequality gives
\[
\Pr\!\left(
|\widehat q_{i,n}-q_i|>\beta(n)
\right)
\le
\frac{\delta}{2K(n+1)^2}.
\]
A union bound over $i$ and $n$ yields
\[
\Pr(\mathcal E^c)
\le
\frac{K-1}{2K}\delta
\sum_{n\ge1}\frac{1}{(n+1)^2}
<
\frac{\delta}{3}.
\]
\end{proof}

The event $\mathcal E$ is anytime: it holds simultaneously over all sample
counts. This property justifies permanent elimination in AIR-I.

\begin{lemma}[Radius]
\label{lem:radius}
For $x\in(0,1]$, define
\[
N(x)
=
\min\left\{
n\ge1:
\beta(n')<x
\ \text{for all }n'\ge n
\right\}
\]
and
\[
\Lambda_x
=
\log\frac{4K}{\delta}
+
4\log\frac{2}{x}.
\]
Then
\begin{equation}
\frac{1}{2x^2}
\le
N(x)
\le
\frac{2\Lambda_x}{x^2}+1
\le
\frac{3\Lambda_x}{x^2}.
\label{eq:radius-bound}
\end{equation}
\end{lemma}

\begin{proof}
The function
\[
g(n)
=
\frac{\log(4K(n+1)^2/\delta)}{2n}
\]
is decreasing for $n\ge1$. Taking
$\bar n=2\Lambda_x/x^2$ gives $g(\bar n)<x^2$, and therefore
$N(x)\le\lceil\bar n\rceil$. The final upper bound follows from
$\Lambda_x/x^2\ge1$. Conversely, $\beta(n)<x$ implies
$g(n)<x^2$, and hence $n>1/(2x^2)$.
\end{proof}

Henceforth we work on $\mathcal E$.

\subsection{Supporting Lemmas}
\label{app:lemmas}

At each epoch, AIR recomputes the switching-point intervals of all switches.
Thus every plausible region
$\mathcal P_i=[\underline\alpha_{i-1},\overline\alpha_i]$
uses current bounds on both neighboring switches, even if one of them has
already been eliminated.

\begin{lemma}[Validity of the bounds]
\label{lem:valid}
For every $j\in[K-1]$ and $i\in[K]$,
\[
\underline\alpha_j
\le
\alpha_j^*
\le
\overline\alpha_j,
\qquad
\underline V_j
\le
V_j^*
\le
\overline V_j,
\qquad
I_i^*\subseteq\mathcal P_i.
\]
\end{lemma}

\begin{proof}
Let
\[
D_j^+=U_{j+1}-L_j,
\qquad
D_j^-=L_{j+1}-U_j,
\qquad
g_j=q_{j+1}-q_j.
\]
On $\mathcal E$,
$D_j^-\le g_j\le D_j^+$. Therefore the definitions of
$\underline\alpha_j$ and $\overline\alpha_j$ bracket
$\alpha_j^*=\Delta c_j/g_j$. The value bounds follow because
$(1-\alpha)q$ decreases in $\alpha$ and increases in $q$.
Finally,
\[
\mathcal P_i
=
[\underline\alpha_{i-1},\overline\alpha_i]
\supseteq
[\alpha_{i-1}^*,\alpha_i^*]
=
I_i^*.
\]
The boundary actions follow by the corresponding conventions.
\end{proof}

\begin{lemma}[Safe elimination]
\label{lem:correct}
The optimal switch $j^*$ is never removed by AIR-I. Hence, whenever AIR-I
terminates, it returns $(j^*,i^*)$.
\end{lemma}

\begin{proof}
Suppose $j^*$ is currently a candidate. For every surviving $k$,
\[
\overline V_{j^*}
\ge
V_{j^*}^*
\ge
V_k^*
\ge
\underline V_k.
\]
Thus
$\overline V_{j^*}\ge\max_k\underline V_k$, so the permanent-elimination
rule retains $j^*$.
\end{proof}

\begin{lemma}[Width]
\label{lem:width}
Fix $j\in[K-1]$ and $x\le\Delta_q/8$. If
$\beta_j,\beta_{j+1}\le x$, then
\begin{equation}
|\mathcal I_j|
\le
\frac{32x}{3\Delta_q},
\qquad
\overline V_j-\underline V_j
\le
\frac{38x}{3\Delta_q}.
\label{eq:width-bound}
\end{equation}
\end{lemma}

\begin{proof}
Let $g=q_{j+1}-q_j\ge\Delta_q$ and
$b=2(\beta_j+\beta_{j+1})\le4x\le g/2$. By
Equation~\eqref{eq:twobeta},
\[
D_j^+\le g+b,
\qquad
D_j^-\ge g-b.
\]
Using $\Delta c_j=\alpha_j^*g$,
\begin{align*}
\overline\alpha_j-\underline\alpha_j
&\le
\alpha_j^*g
\left(
\frac{1}{g-b}
-
\frac{1}{g+b}
\right)\\
&=
\frac{2\alpha_j^*bg}{g^2-b^2}\\
&\le
\frac{32x}{3\Delta_q}.
\end{align*}
Moreover,
\begin{align*}
\overline V_j-\underline V_j
&=(1-\underline\alpha_j)(U_{j+1}-L_{j+1})+(\overline\alpha_j-\underline\alpha_j)L_{j+1}\\
&\le
2x+\frac{32x}{3\Delta_q}\\
&\le
\frac{38x}{3\Delta_q}.
\end{align*}
\end{proof}

\begin{lemma}[Elimination]
\label{lem:elim}
Let $\varepsilon^*=\Delta_q\Delta_P/26$. If
$k\in\mathcal C\setminus\{j^*\}$ and
$\beta_{j^*},\beta_{j^*+1},\beta_k,\beta_{k+1}\le\varepsilon^*$,
then $k$ is removed at the next candidate update.
\end{lemma}

\begin{proof}
Since $\Delta_P\le1$,
$\varepsilon^*\le\Delta_q/8$. Lemma~\ref{lem:width} gives value-interval
width less than $\Delta_P/2$ for both $j^*$ and $k$. Hence
\[
\overline V_k
<
V_k^*+\frac{\Delta_P}{2}
\le
V_{j^*}^*-\frac{\Delta_P}{2}
<
\underline V_{j^*}.
\]
Therefore $k$ is eliminated.
\end{proof}

For action $a$, define the middle-half core
\[
\operatorname{core}(a)
=
\left[
\alpha_{a-1}^*+\frac{w_a}{4},
\,
\alpha_a^*-\frac{w_a}{4}
\right].
\]

\begin{lemma}[Optimistic blocking]
\label{lem:optimism}
If $\alpha\in\operatorname{core}(a)$ is offered, then for every $A\neq a$,
\[
f_a(\alpha)-f_A(\alpha)
\ge
\frac{w_a\Delta_q}{4}.
\]
Consequently, the agent selects either $a$ or an action $A$ satisfying
\[
\beta_A
\ge
\rho,
\qquad
\rho
:=
\frac{w_{\min}\Delta_q}{8}.
\]
\end{lemma}

\begin{proof}
For $A>a$,
\begin{align*}
f_a(\alpha)-f_A(\alpha)
&=
\sum_{b=a}^{A-1}
(\alpha_b^*-\alpha)
(q_{b+1}-q_b)\\
&\ge
\frac{w_a\Delta_q}{4}.
\end{align*}
The case $A<a$ is symmetric.

If $A\neq a$ is selected, UCB optimality implies
\[
\alpha(U_A-q_A)
\ge
\frac{w_a\Delta_q}{4}.
\]
Using $\alpha\le1$ and
$U_A-q_A\le2\beta_A$ gives
$\beta_A\ge w_a\Delta_q/8\ge\rho$.
\end{proof}

\begin{corollary}[Informative budget]
\label{cor:budget}
The total number of optimistic blocking selections over both AIR phases is
at most
\[
B
=
K\,N(\rho).
\]
\end{corollary}

\begin{proof}
A blocking selection of action $A$ requires
$\beta_A\ge\rho$, and hence $N_A<N(\rho)$. Summing over the $K$ actions
gives the claim.
\end{proof}

\begin{lemma}[Grid]
\label{lem:grid}
Let $r_0$ be the smallest integer satisfying
$h_{r_0}\le w_{\min}/4$. Then
\[
2^{r_0}<\frac{8}{w_{\min}}.
\]
For every stage $r\ge r_0$ and every action $a$ whose plausible region is
included in the active grid:
\begin{enumerate}[leftmargin=*,nosep]
\item $\mathbb D_r\cap\operatorname{core}(a)$ is contained in the active grid;
\item $|\mathbb D_r\cap\operatorname{core}(a)|\ge w_a2^r/4$;
\item $|\mathcal G|\le 2^{r+1}\le
\frac{8}{w_{\min}}|\mathbb D_r\cap\operatorname{core}(a)|$.
\end{enumerate}
\end{lemma}

\begin{proof}
The first statement follows from
$\operatorname{core}(a)\subseteq I_a^*\subseteq\mathcal P_a$.
The core has length $w_a/2\ge2h_r$, giving the second statement by grid
counting. The third follows from
$|\mathbb D_r|\le2^{r+1}$ and $w_a\ge w_{\min}$.
\end{proof}

\subsection{Optimal-Pair Identification}
\label{app:pair}

\begin{theorem}[Optimal-pair identification]
\label{thm:pair}
With probability at least $1-\delta$, AIR-I returns $(j^*,i^*)$ after at
most
\begin{equation}
\begin{aligned}
\tau_{\rm pair}
&\le
\frac{300}{w_{\min}^3}
\log\frac{2K}{\delta}+
\frac{40}{w_{\min}}
\left[
N(\varepsilon^*)
+
K N(\rho)
\right],
\end{aligned}
\label{eq:pair-explicit}
\end{equation}
where
\[
\varepsilon^*
=
\frac{\Delta_q\Delta_P}{26},
\qquad
\rho
=
\frac{w_{\min}\Delta_q}{8}.
\]
Consequently,
\begin{equation}
\tau_{\rm pair}
=
\widetilde O\!\left(
\frac{K}
{
w_{\min}\Delta_q^2
\min\{w_{\min},\Delta_P\}^2
}
\right).
\label{eq:pair-rate}
\end{equation}
\end{theorem}

\begin{proof}
Correctness follows from Lemma~\ref{lem:correct}. We bound the number of
interactions on $\mathcal E$.

\noindent\textit{Early stages.}
At stage $r<r_0$, there are at most
$2\cdot4^r\log(2K/\delta)$ epochs and at most $2^{r+1}$ interactions per
epoch. Thus
\[
T_{\rm early}
\le
4\log\frac{2K}{\delta}
\sum_{r<r_0}8^r
\le
\frac{300}{w_{\min}^3}
\log\frac{2K}{\delta}.
\]

\noindent\textit{Termination.}
If AIR-I did not terminate, permanent elimination would eventually leave a
fixed candidate set containing $j^*$ and some $k\neq j^*$. Their adjacent
actions would remain relevant forever. Lemmas~\ref{lem:grid} and
\ref{lem:optimism}, together with the finite budget in
Corollary~\ref{cor:budget}, imply that all these actions are eventually
sampled arbitrarily often. Their confidence radii therefore vanish, and
Lemma~\ref{lem:elim} eliminates $k$, a contradiction.

\noindent\textit{Counting.}
Consider the final non-empty-grid epoch. Immediately before it, some
suboptimal candidate $k$ survives. By Lemma~\ref{lem:elim}, one action
\[
a
\in
\{j^*,j^*+1,k,k+1\}
\]
must satisfy $\beta_a>\varepsilon^*$.
Permanent elimination implies that this fixed action was relevant in every
preceding epoch.

For all epochs at stages at least $r_0$, every core-grid visit is either a
sample of $a$ or an optimistic blocking selection. Hence
\[
\sum
|\mathbb D_r\cap\operatorname{core}(a)|
<
N(\varepsilon^*)
+
K N(\rho).
\]
Using Lemma~\ref{lem:grid}, all such interactions are bounded by
\[
X
=
\frac{8}{w_{\min}}
\left[
N(\varepsilon^*)
+
K N(\rho)
\right].
\]

The final epoch costs at most $4X$: if the preceding stage ends by the
confidence condition, its grid size is controlled by
$\varepsilon^*$; if it ends by the epoch budget, the number of previous
core visits controls the next grid size. Therefore
\[
\tau_{\rm pair}
\le
T_{\rm early}+5X,
\]
which gives Equation~\eqref{eq:pair-explicit}.

Applying Lemma~\ref{lem:radius} to $\varepsilon^*$ and $\rho$ gives
Equation~\eqref{eq:pair-rate}.
\end{proof}

\begin{remark}
The bound has two contributions. The term
\[
\frac{1}
{
w_{\min}\Delta_q^2\Delta_P^2
}
\]
captures the precision required to distinguish the optimal switch from its
closest competitor, while
\[
\frac{K}
{
w_{\min}^3\Delta_q^2
}
\]
captures optimistic exploration of blocking actions. Either term may
dominate.
\end{remark}

\subsection{Incentive Localization}
\label{app:localization}

AIR-II keeps the local action set
\[
\mathcal A_{\rm loc}
=
\{\widehat j,\widehat i,\widehat i+1\}
\cap[K]
\]
and restricts each dyadic grid to the union of their plausible regions.

For $0<\epsilon<w_{\min}$, define
\[
m_\epsilon
=
\min\left\{
\epsilon,\,
\frac{w_{\min}-\epsilon}{2}
\right\},
\qquad
\eta
=
\frac{3\Delta_q}{32}m_\epsilon.
\]

\begin{lemma}[Stopping]
\label{lem:stop}
Suppose
$(\widehat j,\widehat i)=(j^*,i^*)$. If
$\beta_a\le\eta$ for every $a\in\mathcal A_{\rm loc}$, then AIR-II's
stopping condition holds.
\end{lemma}

\begin{proof}
Lemma~\ref{lem:width} gives
\[
|\mathcal I_{j^*}|
\le
m_\epsilon
\le
\epsilon.
\]
If $i^*<K$, it also gives
\[
|\mathcal I_{j^*+1}|
\le
m_\epsilon
\le
\frac{w_{\min}-\epsilon}{2}.
\]
By validity of the switching intervals,
\begin{align*}
\underline\alpha_{j^*+1}
-
\overline\alpha_{j^*}
&\ge
w_{\min}
-
\epsilon
-
\frac{w_{\min}-\epsilon}{2}\\
&=
\frac{w_{\min}-\epsilon}{2}
>
0.
\end{align*}
Thus both stopping conditions hold.
\end{proof}

\begin{theorem}[Incentive localization]
\label{thm:loc}
Fix $0<\epsilon<w_{\min}$. With probability at least $1-\delta$,
AIR-I followed by AIR-II returns $\widehat\alpha$ satisfying
\[
\alpha^*\le\widehat\alpha\le\alpha^*+\epsilon
\]
and lying in the complete-information best-response region of $i^*$.
Moreover,
\begin{equation}
\begin{aligned}
\tau_\epsilon
&\le
\frac{300}{w_{\min}^3}
\log\frac{2K}{\delta}
+
\frac{40}{w_{\min}}
\left[
N(\eta)
+
K N(\rho)
\right],
\end{aligned}
\label{eq:local-explicit}
\end{equation}
and hence
\begin{equation}
\tau_\epsilon
=
\widetilde O\!\left(
\frac{K}
{
w_{\min}\Delta_q^2m_\epsilon^2
}
\right).
\label{eq:local-rate}
\end{equation}
\end{theorem}

\begin{proof}
By Theorem~\ref{thm:pair},
$(\widehat j,\widehat i)=(j^*,i^*)$.

When AIR-II stops, it returns
$\widehat\alpha=\overline\alpha_{j^*}$. By
Lemma~\ref{lem:valid},
\[
\alpha^*
\le
\widehat\alpha
\le
\alpha^*+\epsilon.
\]
If $i^*<K$, the separation condition gives
\[
\widehat\alpha
<
\underline\alpha_{j^*+1}
\le
\alpha_{j^*+1}^*.
\]
Hence $\widehat\alpha$ lies in the complete-information best-response region
of $i^*$.

AIR-II retains the statistics collected by AIR-I but begins its local grid
refinement from the initial stage. If the stopping condition already holds,
no additional interaction is required.

Otherwise, the same termination argument as for AIR-I applies. At stages
fine enough to hit the action cores, every local action is either sampled or
blocked by an informative action, and the latter can happen only finitely
many times. Hence all local confidence radii eventually fall below $\eta$,
after which Lemma~\ref{lem:stop} forces termination.

Immediately before the final local epoch, some local action $a$ therefore
satisfies $\beta_a>\eta$. Since $\mathcal A_{\rm loc}$ is fixed, $a$ has
been relevant throughout AIR-II. Repeating the grid-counting argument gives
\[
X_\epsilon
=
\frac{8}{w_{\min}}
\left[
N(\eta)
+
K N(\rho)
\right]
\]
interactions at stages at least $r_0$ before the final epoch. The early
stages contribute at most
\[
\frac{300}{w_{\min}^3}
\log\frac{2K}{\delta},
\]
and the same final-epoch argument bounds the last sweep by $4X_\epsilon$.
This gives Equation~\eqref{eq:local-explicit}. Equation~\eqref{eq:local-rate}
then follows from Lemma~\ref{lem:radius} and
$\eta=\Theta(\Delta_qm_\epsilon)$.
\end{proof}

\begin{remark}
The condition $\epsilon<w_{\min}$ is required only for the guarantee; AIR
does not use $w_{\min}$. The result certifies complete-information
inducibility. It does not additionally assert that the current UCB learner
must select $i^*$ immediately at $\widehat\alpha$.
\end{remark}

\subsection{Principal Utility}

\begin{corollary}
\label{cor:principal}
On the event of Theorem~\ref{thm:loc},
\[
V(\widehat\alpha)
\ge
V(\alpha^*)-\epsilon.
\]
\end{corollary}

\begin{proof}
Theorem~\ref{thm:loc} places $\widehat\alpha$ in the
complete-information best-response region of $i^*$ and gives
$0\le\widehat\alpha-\alpha^*\le\epsilon$. Therefore
\begin{align*}
V(\alpha^*)-V(\widehat\alpha)
&=
(\widehat\alpha-\alpha^*)q_{i^*}\\
&\le
\epsilon.
\end{align*}
At $\widehat\alpha=\alpha^*$, principal-favoring tie-breaking selects
$i^*$.
\end{proof}

\subsection{Agent Regret}

\begin{theorem}[Agent regret]
\label{thm:regret}
For any adaptive incentive sequence
$\alpha_1,\alpha_2,\ldots\in[0,1]$, the UCB agent satisfies, with probability
at least $1-\delta$, simultaneously for all $T\ge1$,
\begin{equation}
R_A(T)
\le
2K
+
2\sqrt{
2KT
\log\!\left(
\frac{4K(T+1)^2}{\delta}
\right)
}.
\label{eq:agent-regret-bound}
\end{equation}
Consequently,
\[
R_A(T)
=
O\!\left(
\sqrt{
KT\log\frac{KT}{\delta}
}
\right).
\]
\end{theorem}

\begin{proof}
Fix round $t$ and let
$i_t\in\arg\max_i f_i(\alpha_t)$. UCB optimality and
$U_{i_t}\ge q_{i_t}$ imply
\[
\alpha_tU_{A_t}-c_{A_t}
\ge
f_{i_t}(\alpha_t).
\]
Hence
\[
f_{i_t}(\alpha_t)-f_{A_t}(\alpha_t)
\le
2\beta(N_{A_t}(t)).
\]
Grouping by action gives
\[
R_A(T)
\le
2\sum_i
\sum_{n=0}^{M_i-1}
\beta(n),
\]
where $\sum_iM_i=T$. Using
$\sum_{n=1}^{M-1}n^{-1/2}\le2\sqrt M$
and
$\sum_i\sqrt{M_i}\le\sqrt{KT}$
gives Equation~\eqref{eq:agent-regret-bound}.
\end{proof}

\section{Additional Experiments}
\label{app:expt}

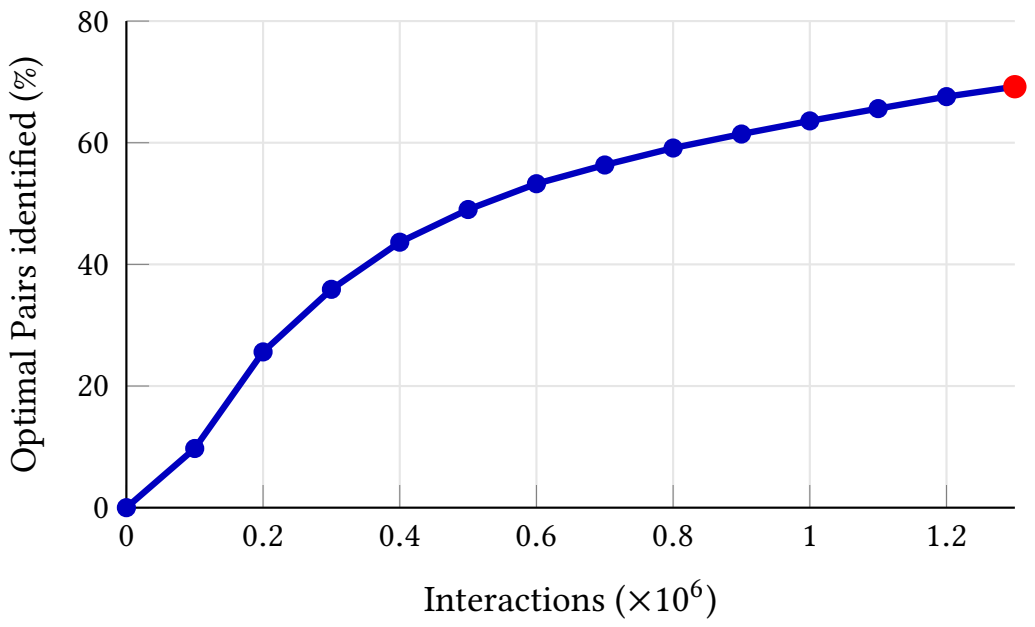
\begin{figure}[t]
\centering
\begin{tikzpicture}
\begin{axis}[
    width=0.88\columnwidth,
    height=4.8cm,
    xmin=0, xmax=1.3,
    ymin=0, ymax=80,
    xlabel={Interactions ($\times 10^6$)},
    ylabel={Optimal Pairs identified (\%)},
    xtick={0,0.2,0.4,0.6,0.8,1.0,1.2},
    ytick={0,20,40,60,80},
    tick label style={font=\scriptsize},
    label style={font=\footnotesize},
    grid=major,
    grid style={gray!20},
    axis lines*=left,
]
\addplot[
    blue!75!black,
    very thick,
    mark=*,
    mark size=1.2pt
] coordinates {
    (0.0,0)
    (0.1,9.73)
    (0.2,25.61)
    (0.3,35.90)
    (0.4,43.65)
    (0.5,49.02)
    (0.6,53.26)
    (0.7,56.34)
    (0.8,59.13)
    (0.9,61.43)
    (1.0,63.59)
    (1.1,65.61)
    (1.2,67.58)
    (1.3,69.21)
};
\addplot[
    only marks,
    red,
    mark=*,
    mark size=2pt
] coordinates {(1.3,69.21)};
\end{axis}
\end{tikzpicture}
\caption{Cumulative optimal-pair identification rate over
$10{,}000$ instances with non-inducible actions, under a
budget of $1.3\times10^6$ interactions.}
\Description{Cumulative optimal-pair identification rate over
$10{,}000$ instances with non-inducible actions, under a
budget of $1.3\times10^6$ interactions.}
\label{fig:noninducible-complexity}
\end{figure}

\paragraph{Non-inducible actions.}
We evaluate generalized AIR-I on $10{,}000$ instances containing
one or two non-inducible actions. 
As described in Algorithm~\ref{alg:air-noninducible},
the generalized AIR-I uses confidence bounds on all
pairwise switching points to eliminate actions certified
as non-inducible or suboptimal, while adaptively refining
the incentive grid.
 Figure~\ref{fig:noninducible-complexity}
shows that the optimal action is correctly identified in
$69.21\%$ of instances within $1.3\times10^6$ interactions,
with no incorrect identifications among completed runs.
The remaining instances exhaust the interaction budget.

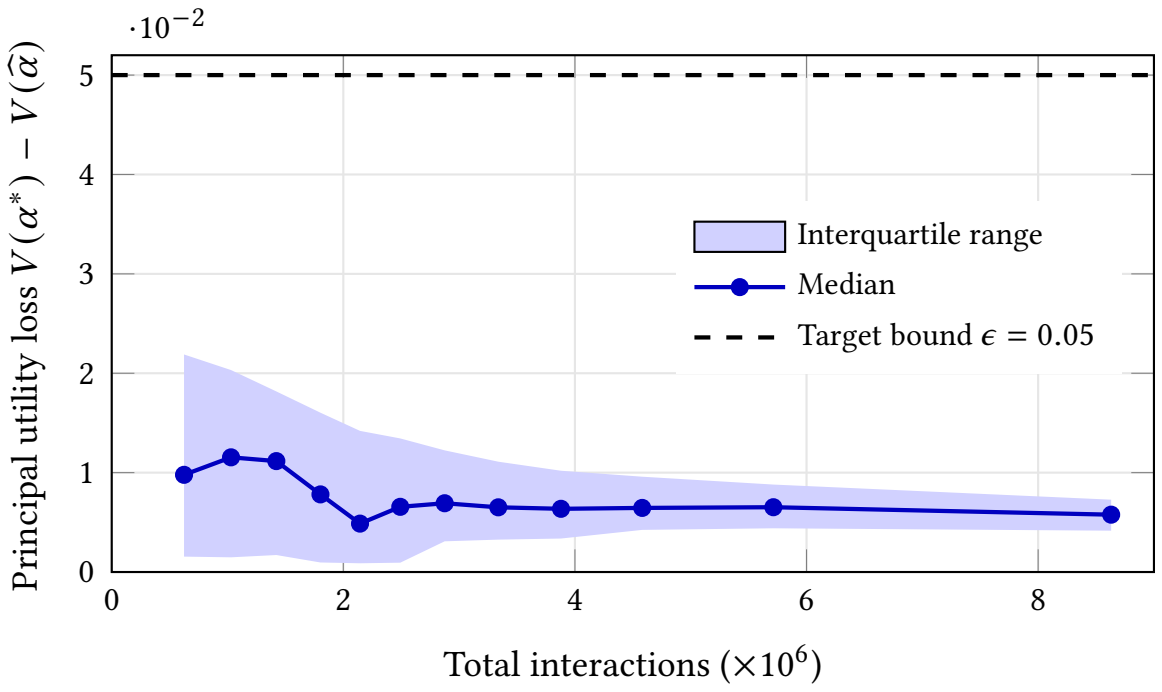
\begin{figure}[t]
\centering
\begin{tikzpicture}
\begin{axis}[
    airplot,
    width=\columnwidth,
    height=5.0cm,
    xmin=0, xmax=9,
    ymin=0, ymax=0.052,
    xlabel={Total interactions ($\times 10^6$)},
    ylabel={Principal utility loss $V(\alpha^*)-V(\widehat\alpha)$},
    xtick={0,2,4,6,8},
    ytick={0,0.01,0.02,0.03,0.04,0.05},
    grid=major,
    grid style={gray!20},
    legend style={
        font=\scriptsize,
        draw=none,
        at={(0.97,0.72)},
        anchor=north east,
        legend columns=1
    },
]

\addplot[
    name path=lower,
    draw=none,
    forget plot
] coordinates {
    (0.62441,0.00155)
    (1.03030,0.00148)
    (1.42152,0.00171)
    (1.80249,0.00096)
    (2.14417,0.00088)
    (2.49176,0.00094)
    (2.87506,0.00309)
    (3.33822,0.00326)
    (3.87972,0.00337)
    (4.58098,0.00424)
    (5.71359,0.00440)
    (8.63050,0.00416)
};

\addplot[
    name path=upper,
    draw=none,
    forget plot
] coordinates {
    (0.62441,0.02189)
    (1.03030,0.02032)
    (1.42152,0.01817)
    (1.80249,0.01603)
    (2.14417,0.01420)
    (2.49176,0.01344)
    (2.87506,0.01224)
    (3.33822,0.01110)
    (3.87972,0.01019)
    (4.58098,0.00959)
    (5.71359,0.00880)
    (8.63050,0.00728)
};

\addplot[
    fill=blue!18,
    draw=none,
    area legend
] fill between[of=lower and upper];
\addlegendentry{Interquartile range}

\addplot[
    blue!75!black,
    thick,
    mark=*,
    mark size=1.3pt
] coordinates {
    (0.62441,0.00978)
    (1.03030,0.01154)
    (1.42152,0.01116)
    (1.80249,0.00781)
    (2.14417,0.00487)
    (2.49176,0.00656)
    (2.87506,0.00692)
    (3.33822,0.00651)
    (3.87972,0.00636)
    (4.58098,0.00645)
    (5.71359,0.00652)
    (8.63050,0.00577)
};
\addlegendentry{Median}

\addplot[
    black,
    dashed,
    thick,
    no marks
] coordinates {
    (0,0.05)
    (9,0.05)
};
\addlegendentry{Target bound $\epsilon=0.05$}

\end{axis}
\end{tikzpicture}

\caption{Principal utility loss of AIR versus total
interactions. The solid curve shows the median, the shaded
region denotes the interquartile range, and the dashed
line indicates the target bound $\epsilon=0.05$.}
\Description{Median principal utility loss with interquartile
range across interaction counts. The loss remains below
the target bound throughout the plotted range.}
\label{fig:air-utility-loss}
\end{figure}

\paragraph{Principal utility loss.}
Figure~\ref{fig:air-utility-loss} shows the principal utility
loss of AIR as a function of total interactions. The median
loss remains well below the target bound $\epsilon=0.05$
across all instances, while the interquartile range narrows
as sample complexity increases. This demonstrates that AIR
returns contracts with consistently low utility loss, often
substantially better than the worst-case guarantee.

\begin{algorithm}[t]
\small
\LinesNumbered
\caption{\textsc{Generalized AIR-I: Non-Inducible Actions}}
\label{alg:air-noninducible}

\KwIn{Actions $[K]$, costs $\{c_i\}_{i=1}^K$,
confidence $\delta$, budget $B$}
\KwOut{Estimated optimal action $\widehat i$ or failure}

Initialize $N_1=0$, $\widehat q_1=0$, $\beta_1=0$;
$N_i=0$, $\widehat q_i=0$, $\beta_i=1$ for $i\ge2$\;
$\mathcal C\leftarrow[K]$,
$r\leftarrow1$, $e\leftarrow0$, $t\leftarrow0$\;

\While{$t<B$}{
    Compute $[L_i,U_i]$ and pairwise crossing bounds
    $[\underline\theta_{j,i},\overline\theta_{j,i}]$
    for all $j<i$\;

    Compute inducibility bounds
    $[\underline a_i,\overline a_i]$ and
    $[\underline b_i,\overline b_i]$
    for all $i\in[K]$\;

    $\mathcal P\leftarrow
    \{i:\underline a_i\le\min(\overline b_i,1)\}$;
    $\mathcal F\leftarrow
    \{i:\overline a_i\le\min(\underline b_i,1)\}$\;

    Compute $\overline V_i=(1-\underline a_i)U_i$
    for $i\in\mathcal P$ and
    $\underline V_i=(1-\overline a_i)L_i$
    for $i\in\mathcal F$\;

    $V_{\max}\leftarrow
    \max_{i\in\mathcal C\cap\mathcal F}
    \underline V_i$
    (set $V_{\max}=-1$ if empty)\;

    $\mathcal C\leftarrow
    \mathcal C\cap\mathcal P\cap
    \{i:\overline V_i\ge V_{\max}\}$\;

    \lIf{$|\mathcal C|\le1$}{\textbf{break}}

    $\mathcal A\leftarrow\mathcal C$\;

    \ForEach{$i\in\mathcal C$}{
        $\mathcal A\leftarrow\mathcal A\cup
        \{j<i:j\in\mathcal P,\,
        \overline\theta_{j,i}\ge\underline a_i\}$\;
    }

    $h_r\leftarrow2^{-r}$;
    $\mathbb D_r\leftarrow\{0,h_r,\ldots,1\}$;
    $n_r\leftarrow\lceil4^r\log(2K/\delta)\rceil$\;

    $\mathcal G\leftarrow
    \mathbb D_r\cap
    \displaystyle\bigcup_{i\in\mathcal A\cap\mathcal P}
    [\underline a_i,\overline b_i]$\;

    \If{$\mathcal G=\emptyset$}{
        $r\leftarrow r+1$;
        $e\leftarrow0$;
        \textbf{continue}\;
    }

    \ForEach{$\alpha\in\mathcal G$}{
        $\textsc{Interact}(\alpha)$;
        $t\leftarrow t+1$\;
        \lIf{$t\ge B$}{\textbf{break}}
    }

    $e\leftarrow e+1$\;

    \If{$\max_{i\in\mathcal A\cap\mathcal P}\beta_i
        \le h_r$ \textbf{or} $e\ge n_r$}{
        $r\leftarrow r+1$;
        $e\leftarrow0$\;
    }
}

\lIf{$|\mathcal C|=1$}{
    \Return unique $\widehat i\in\mathcal C$
}
\Return failure\;

\end{algorithm}

\end{document}